\documentclass[12pt,halfline,a4paper]{ouparticle}

\usepackage[utf8]{inputenc} 
\usepackage[T1]{fontenc}    
\usepackage{lmodern}        
\usepackage{hyperref}       
\usepackage{url}            
\usepackage{booktabs}       
\usepackage{float}
\usepackage{multirow}
\usepackage{multicol}
\usepackage{amsfonts}       
\usepackage{nicefrac}       
\usepackage{microtype}      
\usepackage{lipsum}
\usepackage{fancyhdr}       
\usepackage{amsfonts, amssymb, amsmath, amsthm, mathtools, bm}
\usepackage{bbm}
\usepackage{graphicx}       
\graphicspath{{media/}}     
\usepackage{derivative}
\usepackage[dvipsnames]{xcolor}
\usepackage{dsfont}
\usepackage{algorithm}
\usepackage[noend]{algpseudocode}
\usepackage{lineno}         

\usepackage{tikz}
\usetikzlibrary{calc, decorations.pathreplacing, arrows.meta, positioning}

\usepackage{natbib}
\begin{document}

\title{Banded likelihood enables fast fitting of state-switching animal movement models subject to measurement error or irregular sampling}

\author{
Jan-Ole Fischer$^{1*}$, Brett T. McClintock$^{2,3}$, Kasper Kristensen$^{4}$\\[1.5em]
\parbox{0.97\textwidth}{\footnotesize\raggedright
$^1$Department of Business Administration and Economics, Bielefeld University, Bielefeld, Germany\\
$^2$Marine Mammal Laboratory, NOAA-NMFS Alaska Fisheries Science Center, Seattle, USA\\
$^3$School of Environmental and Forest Sciences, University of Washington, Seattle, USA\\
$^4$National Institute of Aquatic Resources, Technical University of Denmark, Lyngby, Denmark\\[0.5em]
$^*$Corresponding author: \texttt{jan-ole.fischer@mailbox.org}
}
}

\abstract{State-switching movement models formulated as discrete-time hidden Markov models are widely used to infer behavioral modes from animal tracks. However, locations are often observed irregularly in time or with substantial measurement error (particularly in marine environments). Without state switching, treating (unobserved) true locations as latent variables is routine using tools such as the R package \texttt{TMB} because the Hessian is banded and hence computation scales linearly. 
State switching undermines this efficiency, as marginalizing over the states couples every likelihood contribution to the entire history of latent locations. Existing approaches therefore rely on simulation-based methods that can be computationally prohibitive or on two-stage procedures that can induce bias and fail to properly propagate uncertainty. Focusing on commonly used correlated random walks, we show that a banded approximation of the forward algorithm restores linear scaling, enabling fast and efficient approximate maximum likelihood estimation of discrete- and continuous-time state-switching movement models with measurement error using (\texttt{R})\texttt{TMB}.
In simulations, we show that estimates stabilize at modest bandwidths even for highly persistent state processes, quantify the bias from ignoring measurement error, and delineate when state-dependent movement remains identifiable as measurement error increases. Such an investigation of the properties of these models would be very computationally demanding and prohibitively time consuming using exact methods. A case study on Fastloc GPS data from a northern fur seal jointly models the track, the fix acquisition times (as a Markov-modulated Poisson process) and hourly foraging dive counts, all driven by a single latent state process. This allowed identification of three behavioral modes (``surface travel'', ``foraging'', ``transit'') delineated by directional persistence, diving frequency, and fix frequency (where fixes were least likely during ``foraging''), while simultaneously accounting for uncertainty in the trajectory due to location measurement error and irregular sampling. The primary drawback of our approach is that the computational graph built by (\texttt{R})\texttt{TMB} can require substantial memory for long tracks, and reducing the memory footprint is a natural next step. Using our banded likelihood approach, fitting state-switching movement models to error-prone, irregularly sampled tracks no longer requires a choice between a principled joint model and a computationally feasible one.
}

\date{\today}

\keywords{animal movement, correlated random walk, hidden Markov model, RTMB, state-space model, telemetry, TMB}

\maketitle

\begin{spacing}{1.8} 

\section{Introduction}

Animal-borne telemetry has transformed movement ecology. Tags now routinely record thousands of locations per individual \citep[e.g.,][]{kays2015terrestrial}, and the statistical toolbox for analyzing such data has grown accordingly \citep{hooten2017animal}. A central aim is to link movement to latent behavioral modes, such as foraging, resting or transiting, and to understand how switching between these modes depends on animals' internal and external environments.


State-switching correlated random walks (CRWs) are widely used models for this purpose \citep{morales2004extracting, jonsen2005robust, langrock2012flexible,mcclintock2012general}. Within these models, locations follow a CRW whose speed and directional persistence depend on an unobserved state process, typically assumed to be a Markov chain whose transition probabilities may depend on covariates. When locations are observed without error and at regular intervals, such models are discrete-time hidden Markov models (HMMs), and the likelihood can be evaluated exactly and efficiently via the forward algorithm \citep{zucchini2016hidden}. Continuous-time formulations extend this framework to irregularly sampled data \citep{johnson2008continuous, michelot2019state}.

In practice, however, locations are rarely observed without error. Positions obtained from the Argos system, light-based geolocation, or GPS under poor satellite coverage can deviate from the true location by amounts comparable to the distance the animal moves between fixes --- a particularly common situation for marine species. Ignoring this error inflates apparent speed and tortuosity and thereby biases estimates of the state-dependent movement parameters. Moreover, when covariates are extracted at the error-prone observed rather than the true locations, their effects on state switching can be attenuated
. The principled remedy is a state-space treatment in which the true locations are latent variables following the state-switching CRW while observations follow a conditionally independent error model given these true locations \citep{jonsen2005robust, patterson2008state}. Evaluating the likelihood then requires joint integration over the latent (continuous) locations and summation over the latent (discrete) states.

To our knowledge, existing implementations of state-switching CRWs with measurement error rely on Bayesian Markov chain Monte Carlo \citep[MCMC;][]{jonsen2005robust, mcclintock2012general, michelot2019state}, which is computationally demanding and requires careful tuning, precluding routine use for long tracks. 
A common pragmatic alternative is a two-stage approach where a single-state movement model with measurement error is first fitted to predict locations \citep{johnson2008continuous, jonsen2020continuous} and an HMM is then fitted to the smoothed track, possibly across multiple imputations to propagate location uncertainty \citep{mcclintock2017incorporating, scharf2017imputation,mcclintock2018momentuhmm}. While this is fast and convenient, the first-stage model ignores the state structure, so the track is reconstructed under a misspecified movement model. Move persistence models avoid discrete states altogether by letting persistence vary continuously over time \citep{jonsen2019movement}; they are fast, but do not yield interpretable behavioral states or a switching process.

For movement models without state switching, approximate maximum likelihood estimation via the Laplace approximation, as implemented in Template Model Builder \citep[\texttt{TMB};][]{kristensen2015tmb} and its pure-\texttt{R} interface \texttt{RTMB} \citep{kristensen2025rtmb}, has become a routine tool \citep{albertsen2015fast, jonsen2020continuous, auger2021guide, dupont2026inferring}. 
Its speed relies on the fact that in a \emph{single-state} CRW, latent locations (and velocities) are Markov, so the Hessian of the joint negative log-likelihood with respect to these locations is banded, and the cost of the Laplace approximation grows linearly with the number of locations. State switching destroys this structure because marginalizing over the discrete states via the forward algorithm makes each likelihood contribution depend on the entire history of latent locations, so the Hessian is dense and the cost grows quadratically, which is prohibitive for tracks of realistic size. However, \citet{fischer2026fast} recently proposed a banded approximation to the forward algorithm, which exploits the fact that the forward recursion forgets its initialization exponentially fast. By truncating the conditioning to a finite window of predecessors at negligible approximation cost, the Hessian becomes banded and the linear scaling of the state-independent case is recovered.

As a practical alternative to exact but computationally demanding Bayesian MCMC, we show that this banded forward algorithm can be used to fit state-switching CRWs with measurement error by approximate maximum likelihood in both \texttt{TMB} and \texttt{RTMB}. 
We consider a discrete-time model for regularly sampled data and its continuous-time version for irregularly sampled data, and in both allow the state-switching dynamics to depend on spatial covariates evaluated at the latent true locations. 
We show that estimates stabilize at modest bandwidths even for highly persistent state processes, at a cost that scales linearly in the track length.
In simulation experiments, we quantify the bias incurred by ignoring measurement error and show that the error model largely removes it, including for covariate effects on state switching. Moreover, we investigate when state-dependent movement remains identifiable in continuous time, depending on the magnitude of the measurement error relative to the movement between observations and on the sampling interval. Finally, we apply the continuous-time model to Fastloc GPS data from a northern fur seal \citep{kuhn2009advances}, jointly modelling the movement process, the fix acquisition times, and the hourly foraging dive counts as driven by a common latent behavioral state process.

\section{State-switching correlated random walks}

\label{sec:models}

We first describe discrete-time models for \emph{regularly sampled} data and then continuous-time models for \emph{irregularly sampled} data.

\subsection{Discrete-time models}

\label{subsec:dt_models}

If positional data are recorded regularly in time, bivariate positions $\bm \mu_t = (\mu_t^x, \mu_t^y)$ can be modeled as a correlated random walk. \citet{jonsen2005robust} proposed modelling the differences of consecutive locations as an autoregressive process of order one. Specifically, defining the difference vectors $\bm d_t = \bm \mu_t - \bm \mu_{t-1}$, we write the transition equation as
\begin{equation}
\label{eqn:CRW_discrete}
    \bm d_t = \gamma \bm d_{t-1} + \bm \eta_t, 
\end{equation}
where $\gamma \in (-1, 1)$ is a scalar persistence parameter, $\bm \eta_t$ is an independent sequence of $\mathcal{N}_2(0, \bm \Sigma_\eta)$ random variables, $\mathcal{N}_2$ is a bivariate normal distribution, and $\bm \Sigma_\eta$ is the associated variance-covariance matrix. 
For simplicity, we set the mean turning angle to zero but the approach developed below applies equally to the more general model of \citet{jonsen2005robust}.
Equation~\eqref{eqn:CRW_discrete} then immediately implies the transition densities 
$\bm d_t \mid \bm d_{t-1} \sim \mathcal{N}_2(\gamma \bm d_{t-1}, \bm \Sigma_\eta)$. 
A popular choice is to assume $\bm \Sigma_\eta = \sigma^2 \bm I_2$, where $\sigma > 0$ is a scalar and $\bm I_2$ is the $2 \times 2$ identity matrix  giving equal and independent variance in the $x$- and $y$-direction. The persistence $\gamma$ is the autocorrelation between successive steps and controls the directional persistence of the track, where values near $1$ produce straight, directed movement and values near $0$ a tortuous, diffusive path. The scale $\sigma$ sets the size of the random step increments and hence the animal's speed. Letting both differ between states $1, \dots, S$, allows the model to incorporate separate behavioral modes, e.g., fast, directed transiting from slow, tortuous foraging. The model parameters are then indexed by state, which we denote by $\gamma_s$ and $\sigma_s$ for $s = 1, \dots, S$. Switching between the states is driven by a discrete-valued process $\{s_t\}$, with $s_t \in \{1, \dots, S\}$ for all $t$, which is usually assumed to be a first-order Markov chain characterized by its $S \times S$ transition probability matrix $\bm \Gamma^{(t)}$, 
with $\Gamma_{ij}^{(t)} = \Pr(s_t = j \mid s_{t-1} = i)$ and initial distribution $\bm \delta^{(1)} = \bigl( \Pr(s_1 = 1), \dots, \Pr(s_1 = S)\bigr)$.

\subsection{Continuous-time models}
\label{subsec:ct_models}

If observations are collected irregularly in time, 
the model described in the previous section should be replaced by one that operates in \emph{continuous} time. 
The natural continuous-time alternative to modelling differences of consecutive locations is to consider velocities, i.e.\ the time derivative of position. 
Let $\bm \mu_t = (\mu_t^x, \mu_t^y)$ and $\bm \nu_t = (\nu_t^x, \nu_t^y)$ denote location and velocity in the $x$ and $y$ direction at time $t \in [0, \infty)$. 
Following \citet{johnson2008continuous}, their joint process follows the system of stochastic differential equations (SDEs)
\begin{equation}
\label{eqn:ctcrw_sde}
   \begin{cases}
    d \bm \mu_t = \bm \nu_t dt\\
    d \bm\nu_t = -\beta \bm\nu_t dt + \sigma d\bm B_t,
\end{cases} 
\end{equation}
where $\bm B_t$ denotes standard bivariate Brownian motion, $\beta > 0$ is the velocity reversion rate, i.e., the rate at which the velocity is pulled back towards zero, and $\sigma > 0$ is the diffusion coefficient of the velocity process. The velocity memory $1/\beta$ is the time scale over which directional persistence is retained, and $\gamma = \exp(-\beta)$ is the velocity autocorrelation over one time unit --- the continuous-time analogue of the persistence parameter of Section~\ref{subsec:dt_models}. 
This model corresponds to an Ornstein-Uhlenbeck process \citep{uhlenbeck1930theory} for the velocities $\bm \nu_t$, and the solution to the joint system is often called an \emph{integrated} Ornstein-Uhlenbeck process \citep{calabrese2016ctmm,michelot2019state}.
Similar to its discrete-time counterpart, Equation~\eqref{eqn:ctcrw_sde} describes an \emph{isotropic} formulation, resulting in the independence of the $x$ and $y$ components of $\bm \mu_t$ and $\bm \nu_t$. For each dimension $d \in \{x, y\}$, the joint process defined by $\bm{z}_t^d = (\mu_t^d, \nu_t^d)$ is a Markov process with closed-form Gaussian transition densities \citep{johnson2008continuous, michelot2019state}, given in Appendix~\ref{app:ou_transition}.

As in the discrete-time formulation, state-switching can be incorporated by considering state-specific parameters $\beta_{s_t}$ and $\sigma_{s_t}$ and, naturally, a \emph{continuous-time} Markov chain $\{s_t\}$ \citep{blackwell1997random, michelot2019state} on $S$ states, determining which parameters are active at any given time point $t \ge 0$.
Such a continuous-time Markov chain is characterized by the infinitesimal generator matrix
\begin{equation*}
    \bm{Q} = \begin{pmatrix}
        -q_{1} & q_{12} & \dots & q_{1S}\\
        q_{21} & -q_{2} & \dots & q_{2S}\\
        \vdots & \vdots & \ddots & \vdots\\
        q_{S1} & q_{S2} & \dots & -q_{S}
\end{pmatrix},   
\end{equation*}
where for $i \neq j$, $q_{ij}$ are non-negative transition rates and $q_i = \sum_{j\neq i} q_{ij}$ for all $i$. 
For a time difference $\Delta_i = t_i - t_{i-1}$, the transition probabilities $\Pr(s_{t_i} = j \mid s_{t_{i-1}} = i)$ are given as the corresponding elements of the matrix $\bm \Gamma(\Delta_i) = \exp(\bm Q \Delta_i)$ 
\citep{norris1997markov, mews2025build}. 
Evaluating the likelihood of state-switching continuous-time CRWs via the closed-form transition densities relies on the so-called \emph{snapshot property} \citep{glennie2023hidden}: the state is assumed constant over each interval, whereas several unobserved transitions may occur between consecutive observations when the intervals are large relative to the state-switching rates.
Accounting exactly for all possible state sequences is feasible only in a computationally demanding Bayesian treatment \citep{michelot2019state}, and \citet{grainger2025finch} mitigate the violation in a simpler random-walk model by allowing at most three switches per interval to then perform numerical integration. 
In this work, we take the more pragmatic route of ensuring $\Delta_i \leq 1/\max_j(q_j)$ as is typically assumed in discrete-time formulations. 

\subsection{Accounting for positional error}

If the movement process $\{\bm \mu_t\}$ is masked by positional error, both models may be augmented by a measurement layer. Specifically, we consider the additive noise model
\begin{equation*}
    \bm y_{t_i} = \bm \mu_{t_i} + \bm \varepsilon_{i},
\end{equation*}
at (regular or irregular) observation times $t_1, \dots, t_n$. The random error terms $\bm \varepsilon_{i}$ are independent innovations, often following a bivariate normal distribution $\bm \varepsilon_i \sim \mathcal{N}(\bm 0, \bm\Sigma_\varepsilon)$, or a bivariate student $t$-distribution if errors are heavy-tailed.
For GPS data it is commonly assumed that the error is isotropic --- i.e.\ invariant to rotation --- by setting $\bm\Sigma_\varepsilon = \sigma_{err}^2 \bm I_2$, with $\sigma_{err}$ to be estimated. 
Argos data currently come with error ellipses (based on Kalman filtering) which can be translated into a covariance matrix at each time point ($\bm \Sigma_{\varepsilon_i}$), which is then assumed known and fixed (up to a potential scaling; e.g., \citealp{mcclintock2015modelling}).

\section{Statistical inference}

\label{sec:inference}

\subsection{Approximate marginal likelihood via (R)TMB}

Consider observed locations $\bm y = (\bm y_1, \dots, \bm y_n)$ at regularly or irregularly spaced times $t_1, \dots, t_n$.
Maximum likelihood estimation requires the latent variables $\bm z_i$ to be integrated out of the joint likelihood, where $\bm z_i = \bm \mu_i$ for discrete-time models and $\bm z_i = (\mu_i^x, \nu_i^x, \mu_i^y, \nu_i^y)$ for continuous-time models, which additionally include the velocities. The joint density $f(\bm z)$ follows from the Gaussian transition densities and the forward algorithm, which marginalizes over the discrete states $\{s_t\}$ (Section~\ref{subsec:forward}), and the marginal likelihood of the observations is
\begin{equation}
    \label{eqn:marginal_L}
    \mathcal{L}(\bm{\theta}) = \int f(\bm{y} \mid \bm{z}) f(\bm z) \; d\bm{z},
\end{equation}
where $f(\bm{y} \mid \bm{z})$ is a product of conditionally independent densities for $\bm{y}_i$ given $\bm \mu_i$, and $\bm \theta$ collects all model parameters. 
Since this integral is analytically intractable, we perform a \textit{Laplace approximation}. 
Suppressing the dependence on the data $\bm{y}$, we define the negative joint log-likelihood $g(\bm{z}, \bm{\theta}) = - \log f(\bm{y} \mid \bm{z}) - \log f(\bm z)$, such that $\mathcal{L}(\bm{\theta}) = \int \exp\bigl( -g(\bm{z}, \bm{\theta})\bigr) \, d\bm{z}$.
The Laplace approximation then proceeds by a second-order Taylor approximation of $g(\cdot, \bm \theta)$ about its minimum $\Hat{\bm{z}}_{\theta} = \text{argmin}_{\bm{z}} \, g(\bm z, \bm \theta)$ for a given parameter vector $\bm{\theta}$. Substituting this quadratic approximation yields an analytic solution to the integral, resulting in the 
approximate marginal negative log-likelihood
\begin{equation}
    \label{eqn:laplace_llk}
   -\log \mathcal{L}^*(\bm{\theta}) = 
   g(\hat{\bm{z}}_\theta, \bm{\theta})
   + \frac{1}{2} \log \vert \bm{H}_\theta \vert
   - q \log \sqrt{2 \pi} ,
\end{equation}
where $q = \text{dim}(\bm z)$, i.e.\ $q=2n$ for discrete-time models or $4n$ for continuous-time models, $\bm{H}_\theta = g^{\prime \prime}(\hat{\bm{z}}_\theta, \bm{\theta})$ is the second derivative of $g$, evaluated at the optimum $\hat{\bm{z}}_\theta$ and $\vert \cdot \vert$ denotes the determinant.

In practice, the Laplace approximation is automated by \texttt{TMB} \citep{kristensen2015tmb} and its \texttt{R} interface \texttt{RTMB} \citep{kristensen2025rtmb}, only requiring users to implement $g$.
Automatic differentiation then provides the derivatives required for a fast inner Newton optimization (to determine $\hat{\bm z}_\theta$) and returns \eqref{eqn:laplace_llk} with its gradient with respect to $\bm\theta$, for use with any standard quasi-Newton optimizer in \texttt{R}.
We use both \texttt{TMB}, where $g$ is written in \texttt{C++}, and \texttt{RTMB}, where $g$ is \texttt{R} code, to show that analysts may simply pick the package they are most accustomed to. Predicted latent variables $\hat{\bm z}_{\hat{\bm \theta}}$ --- here the smoothed track --- are immediately available after fitting, together with an approximate joint precision matrix of $\bm z$ and $\bm \theta$ for uncertainty quantification based on the approximate joint multivariate normal distribution \citep{bates1988nonlinear}.


In order for the approach to scale to high-dimensional $\bm z$, the Hessian matrix $\bm H_\theta$ in Equation~\eqref{eqn:laplace_llk} needs to be \emph{sparse}, that is, many cross derivatives with respect to $\bm z_i$ and $\bm z_j$ need to be exactly zero for $i \neq j$. 
If this is the case, (\texttt{R})\texttt{TMB} automatically detects the sparsity pattern and only computes the non-zero elements of $\bm H_\theta$, which drastically reduces the computational load. 
However, without any sparsity pattern, the cost is at least quadratic in $n$ (e.g., $n^2$ entries to evaluate and cubic cost for the operations that follow), thereby making the Laplace approximation prohibitive even for moderate sample sizes (e.g.\ $n > 500$).

Two features of $g$ determine whether $\bm{H}_\theta$ is sparse. The observation term factorizes across time,
\begin{equation*}
    \log f(\bm{y} \mid \bm{z}) = \sum_{i=1}^{n} \log f(\bm{y}_i \mid \bm{z}_i),
\end{equation*}
so each summand involves a single time point and contributes only to the diagonal of $\bm{H}_\theta$. The process term $\log f(\bm{z})$, in contrast, is sparse only when the latent process is Markov of some finite order --- that is, when each value depends on a fixed number of its predecessors. 
The single-state correlated random walk of Section~\ref{subsec:dt_models} is of this kind. Since the random effects integrated out by (\texttt{R})\texttt{TMB} are the locations $\bm z_i = \bm\mu_i$, it is their joint density that must be banded. Written in terms of locations, the difference recursion $\bm d_t = \gamma \bm d_{t-1} + \bm\eta_t$ becomes the second-order autoregression
\begin{equation*}
   \bm\mu_t \mid \bm\mu_{t-1}, \bm\mu_{t-2}
    \sim \mathcal N_2\bigl(\bm\mu_{t-1} + \gamma(\bm\mu_{t-1} - \bm\mu_{t-2}),\, \bm\Sigma\bigr), 
\end{equation*}
so the joint log-density is a sum of terms that each couple only three consecutive locations. All cross-derivatives between locations more than two time steps apart are therefore exactly zero, the Hessian is banded with a bandwidth of $k=2$, and the Laplace approximation scales \emph{linearly} in $n$.
State switching breaks this structure because marginalizing over the discrete states via the forward algorithm makes each term depend on the entire process history, rendering $\bm H_\theta$ dense.

\subsection{The banded forward algorithm}
\label{subsec:forward}

Evaluating the joint density $f(\bm z_1, \dots, \bm z_n)$ of the state-dependent process requires marginalizing over the hidden state sequence $\{s_t\}$ via the forward algorithm \citep{zucchini2016hidden}. 
The first location(s) of a track have no predecessors, so their density is not defined by the movement model. We therefore condition on them and mostly suppress this from the notation. 
We write
$\bm P_i = \operatorname{diag}\bigl( f_1(\bm z_{i+1} \mid \bm z_i), \dots,
f_S(\bm z_{i+1} \mid \bm z_i) \bigr)$
for the state-dependent transition densities attached to $t_i$, i.e.\ those
governed by the state prevailing over the interval that follows, and
$\bm\Gamma^{(i)}$ for the transition probability matrix between $t_{i-1}$ and
$t_i$, defined via the matrix exponential $\exp(\bm Q \Delta_i)$
in continuous time. The log-likelihood can then be written as
\begin{equation}
\label{eqn:log_likelihood}
\log f(\bm z_2, \dots, \bm z_n \mid \bm z_1)
= \log \underbrace{\bigl(\bm\delta^{(1)} \bm P_1 \bm 1^\top\bigr)}_{f(\bm z_2 \mid \bm z_1)}
+ \sum_{i=2}^{n-1} \log
\underbrace{\bigl(\bm\phi_{i-1} \bm\Gamma^{(i)} \bm P_i \bm 1^\top\bigr)}
          _{f(\bm z_{i+1} \mid \bm z_1, \dots, \bm z_{i})},
\end{equation}
where $\bm 1 = (1, \dots, 1)$ and the $\bm \phi_i$'s are called \emph{scaled forward variables} that follow the recursion
\begin{equation*}
   \bm\phi_1 = \frac{\bm\delta^{(1)} \bm P_1}{\bm\delta^{(1)} \bm P_1 \bm 1^\top}, \qquad
\bm\phi_i = \frac{\bm\phi_{i-1} \bm\Gamma^{(i)} \bm P_i}
                 {\bm\phi_{i-1} \bm\Gamma^{(i)} \bm P_i \bm 1^\top},
\qquad i = 2, \dots, n-1. 
\end{equation*}
Each summand in \eqref{eqn:log_likelihood} depends on the entire process history through $\bm\phi_{i-1} = \bm\phi_{i-1}(\bm z_1, \dots, \bm z_{i-1})$, reflecting the fact that the state-dependent process of an HMM is not itself Markov. The Hessian of \eqref{eqn:log_likelihood} with respect to $\bm z$ is therefore dense, which is precisely what prohibits efficient inference via (\texttt{R})\texttt{TMB}.


To restore sparsity, \citet{fischer2026fast} proposed truncating the memory of the forward recursion blockwise. The sum in \eqref{eqn:log_likelihood} is split into fixed blocks of length $k$, the \emph{bandwidth}, and for each block the recursion is restarted from a fixed probability vector at the start of the \emph{preceding} block, rather than from the exact forward variable that carries information from the entire history. Each likelihood contribution thus conditions on between $k$ and $2k$ preceding time points, so cross-derivatives vanish for observations more than $2k$ steps apart, the Hessian is banded \citep[see Figure 2 in][]{fischer2026fast}, and (\texttt{R})\texttt{TMB} recovers the linear-in-$n$ scaling of the state-independent case.
The approximation neglects dependence beyond this window and is justified by the geometric forgetting of ergodic Markov chains: the error decays as $\mathcal{O}(\tau^k)$ for some $\tau \in (0,1)$ \citep{fischer2026fast}. In practice, $k$ should be tuned to the persistence of the state process; a simple check is to refit with $k$ increased by, say, $5$ and confirm that the estimates are unchanged to the required precision. The banded algorithm is implemented in the \texttt{R} package \texttt{LaMa} \citep{koslikLaMa2026}.

\section{Simulation experiments}
\label{sec:sims}

To validate the banded approximation and to assess the role of measurement error, we conducted four simulation experiments. The first, on the accuracy and computational cost of the banded likelihood, is presented in Section~\ref{subsec:accuracy_cost}. The other three, on the bias from ignoring measurement error and the identifiability of state-dependent movement in continuous time, are reported in full in Appendix~\ref{app:sims} and summarized in Section~\ref{subsec:me_identifiability}.

\subsection{Accuracy and cost of the banded likelihood}
\label{subsec:accuracy_cost}

The banded forward algorithm of Section~\ref{subsec:forward} replaces the exact likelihood by an approximation whose error vanishes geometrically in the bandwidth $k$, in return for a sparse Hessian. 
To assess how large $k$ must be in practice, and the computational gains of the approximation, we conducted a simulation experiment using the discrete-time state-switching CRW of Section~\ref{subsec:dt_models} with $S = 2$ states. We set the persistence and speed parameters to $\bm\gamma = (0.1, 0.9)$ and $\bm\sigma = (3, 7)$, corresponding to slow, tortuous movement in state~1 and fast, directed movement in state~2, and the transition probability matrix to
\begin{equation*}
    \bm\Gamma = \begin{pmatrix} 0.99 & 0.01 \\ 0.01 & 0.99 \end{pmatrix}.
\end{equation*}
Such a highly persistent state process is the most challenging case for the banded approximation, since the forward recursion then forgets its initialization only slowly \citep{fischer2026fast}. Locations were observed with isotropic Gaussian error $\bm\Sigma_\varepsilon = \sigma_{err}^2 \bm I_2$, where $\sigma_{err} = 0.6$ (20\% of $\sigma_1$) was fixed at its true value to isolate the effect of the banding. We simulated 100 tracks of length $n = 5{,}000$ and fitted each with \texttt{RTMB} at bandwidths $k \in \{2, 5, 10, 20, 30\}$, estimating the off-diagonal entries of $\bm\Gamma$ on the logit scale. An exact fit is computationally infeasible at this track length, but since the banded likelihood approaches the exact one as $k$ grows, we can instead check at which bandwidth the estimates stabilize, taking $k = 30$ as the reference.

\begin{figure}
    \centering
    \includegraphics[width=0.9\textwidth]{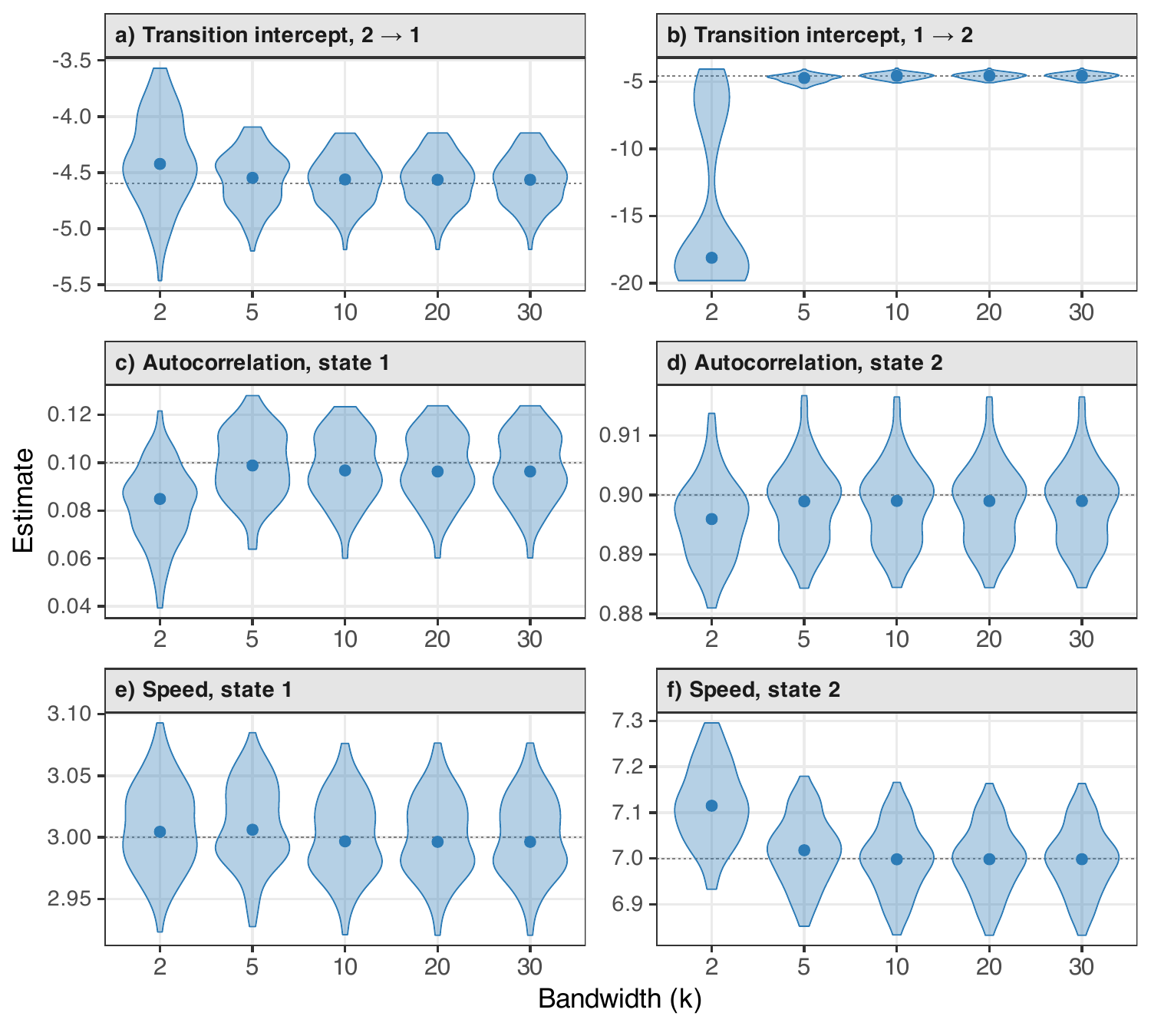}
    \caption{Distribution of the estimates over 100 simulated tracks by bandwidth $k$, for a two-state discrete-time CRW with $\Gamma_{ii} = 0.99$ and measurement error $\sigma_{err} = 0.6$. Dots indicate medians and dashed lines the true parameter values.}
    \label{fig:bandwidth}
\end{figure}

Figure~\ref{fig:bandwidth} shows the distribution of the estimates for each bandwidth. At $k = 2$, the approximation breaks down, as expected.
With only two steps of memory, the restarted forward variable carries too little information about the current state to identify the state process, and in 67 of the 100 datasets the fitted chain essentially never leaves state~1. This also biases the movement parameters, underestimating the autocorrelation in state~1 and overestimating the speed in state~2. 
Since every bandwidth was applied to the same datasets, the approximation error can be separated from sampling variability by comparing the estimates per dataset (Table~\ref{tab:bandwidth}). The mean absolute differences to the estimates at $k = 30$ shrink by at least an order of magnitude for every five steps of $k$, as expected from the geometric error bound. At $k = 5$, a systematic deviation remains. It is largest for the transition intercept from state~1 to state~2, where it is comparable to the sampling variability. At $k = 10$, all differences are below 5\% of the between-dataset standard deviation, and at $k = 20$ they are below $3 \cdot 10^{-5}$, i.e.\ numerically negligible.

\begin{table}
    \centering
    \begin{tabular}{lrrrrrr}
    \toprule
    & $\gamma_1$ & $\gamma_2$ & $\sigma_1$ & $\sigma_2$ & $\alpha^{(1,2)}_0$ & $\alpha^{(2,1)}_0$ \\
    \midrule
    $k=5$  & $2.2 \cdot 10^{-3}$ & $2.4 \cdot 10^{-4}$ & $1.0 \cdot 10^{-2}$ & $1.9 \cdot 10^{-2}$ & $1.9 \cdot 10^{-1}$ & $5.5 \cdot 10^{-2}$ \\
    $k=10$ & $3.3 \cdot 10^{-4}$ & $3.9 \cdot 10^{-5}$ & $1.2 \cdot 10^{-3}$ & $1.4 \cdot 10^{-3}$ & $9.4 \cdot 10^{-3}$ & $5.6 \cdot 10^{-3}$ \\
    $k=20$ & $1.2 \cdot 10^{-6}$ & $5.3 \cdot 10^{-7}$ & $4.7 \cdot 10^{-6}$ & $8.5 \cdot 10^{-6}$ & $1.5 \cdot 10^{-5}$ & $2.9 \cdot 10^{-5}$ \\
    \midrule
    SD     & $1.4 \cdot 10^{-2}$ & $6.6 \cdot 10^{-3}$ & $3.2 \cdot 10^{-2}$ & $7.3 \cdot 10^{-2}$ & $2.2 \cdot 10^{-1}$ & $2.2 \cdot 10^{-1}$ \\
    \bottomrule
    \end{tabular}
    \caption{Mean per-dataset absolute difference between the estimates obtained at bandwidth $k$ and at $k=30$, over $100$ datasets, together with the between-dataset standard deviation of the estimates at $k=30$ (last row).}
    \label{tab:bandwidth}
\end{table}

\begin{figure}
    \centering
    \includegraphics[width=1\linewidth]{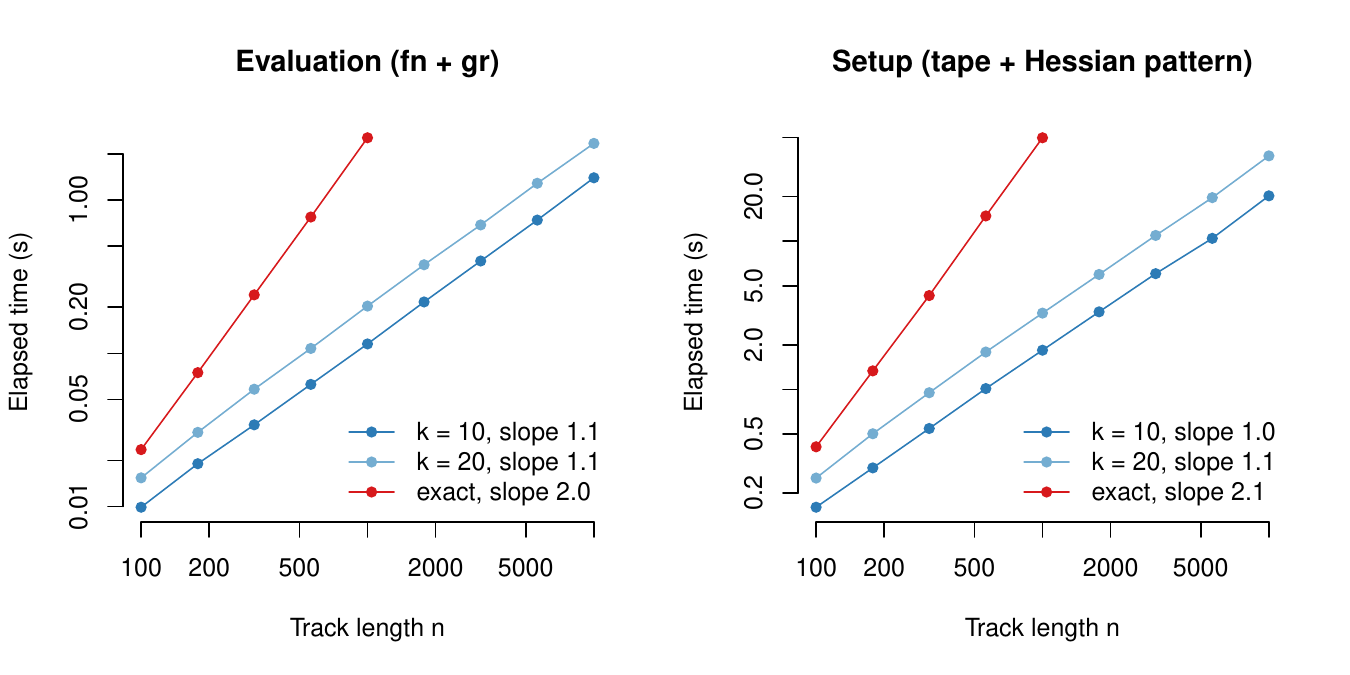}
    \caption{Elapsed time (in seconds) against track length $n$ for the discrete-time CRW with measurement error, using the banded forward algorithm at bandwidths $k = 10$ and $k = 20$ and the exact forward algorithm. Left: one evaluation of the Laplace-approximated objective and its gradient. Right: the one-off construction of the computational graph and sparsity pattern. Means over 30 simulated tracks, the same tracks in each case; slopes fitted over the four largest $n$; the exact forward algorithm was evaluated up to $n = 1000$ only. Timings on a machine with 64~GB of RAM.}
    \label{fig:scaling}
\end{figure}

For the same model, we also measured how the computational cost of the Laplace approximation grows with the track length, with and without banding.
The computational benefit is substantial (Figure~\ref{fig:scaling}). Evaluating the Laplace-approximated objective and its gradient scales as $\mathcal{O}(n^{1.1})$ at both $k = 10$ and $k = 20$, against $\mathcal{O}(n^{2})$ for the exact forward algorithm, the latter reflecting the dense Hessian. At $n = 1{,}000$, one evaluation takes 0.15\,s at $k = 10$ and 18\,s with the exact forward algorithm. The one-off construction of the computational graph and its sparsity pattern scales in the same way. 
Increasing the bandwidth from $k = 10$ to $k = 20$ does not change this linear scaling but only makes each evaluation more expensive by a roughly constant factor.
The exact likelihood could only be evaluated up to $n = 1{,}000$, beyond which the computational graph of the dense Hessian exceeded memory requirements, and the resulting swapping to disk would have inflated its timings beyond the actual computational cost. For long tracks, memory use rather than run time is thus the binding constraint.


\subsection{Measurement error and identifiability}
\label{subsec:me_identifiability}

Three further simulation experiments, reported in full in Appendix~\ref{app:sims}, assess the consequences of measurement error for inference and its limits. One uses the discrete-time CRW and two use the continuous-time CRW (CTCRW).

\paragraph{Discrete time}
In discrete time, we used the two-state CRW with the movement parameters of Section~\ref{subsec:accuracy_cost}, and modeled the transition probabilities as functions of a spatial covariate evaluated at the latent true locations. We considered measurement error levels $\sigma_{err}$ of 5, 10, 20 and 30\% of the smaller movement standard deviation $\sigma_1$, with $\sigma_{err}$ fixed at its true value. For each level, we simulated 100 tracks of length $n = 5{,}000$ and fitted two models to each: the state-space model, at bandwidth $k = 25$, and a baseline model that treats the observed locations as error-free.

Up to $\sigma_{err}$ of about 10\% of $\sigma_1$, ignoring the measurement error was largely inconsequential. Beyond that, the baseline model underestimated persistence and overestimated speed. It also attenuated the covariate effects on state switching, because it evaluated the covariate at the observed locations instead of the true ones. The state-space model, in contrast, recovered the state-dependent movement parameters with negligible bias at all error levels, including 30\%. For the transition parameters, it removed the bias up to 20\%, even though the covariate was evaluated at locations that were themselves integrated out. Only at 30\% did the covariate slopes remain attenuated, if less so than under the baseline model. At this level, the latent locations were no longer recovered precisely enough to remove the errors-in-variables effect entirely.

Decoding accuracy was similar under both models. The two states are well separated in this scenario, so the most likely state sequence is fairly insensitive to moderately biased state-dependent parameters (Appendix~\ref{sec:dt_sims}).

\paragraph{Continuous time}
In continuous time, we used the two-state CTCRW of Section~\ref{subsec:ct_models}, with transition rates depending on the same spatial covariate, and estimated $\sigma_{err}$ alongside the other parameters. The first experiment used two clearly distinct states, while the second used two less distinct states, as in Appendix~C of \citet{michelot2019state}. In both, we varied the measurement error, $\sigma_{err} \in \{10^{-6}, 0.1, 0.5, 2\}$, as well as the sampling interval, which we controlled by thinning finely simulated tracks by a factor of 10 or 100 to $n = 1{,}000$ irregularly spaced observations. Each of the 100 datasets per scenario was fitted with bandwidth $k = 10$, and state switches were restricted to the observation times.

The movement parameters of each state were recovered well, unless the state's expected displacement between observations was small relative to $\sigma_{err}$. In that case, the movement signal was masked by the error: the persistence of the state was underestimated and its diffusion coefficient overestimated. The exact Bayesian analysis in Appendix~C of \citet{michelot2019state} shows the same masking in the same setting. This indicates that the data contain little information about the movement of such a state, and that the masking is not an artifact of our approximations. Very coarse sampling additionally biased the estimates for the slower state, because the snapshot property was then violated. Each fit to $n = 1{,}000$ observations, that is, $4{,}000$ random effects, took about one minute using \texttt{TMB} (Appendix~\ref{sec:ct_sims}).


\section{Case study: northern fur seal}
\label{sec:case_study}

\subsection{Data and setup}

We illustrate our method using tracking data collected from a nursing female northern fur seal ({\it Callorhinus ursinus}) in the Pribilof Islands of Alaska, USA (see \citealp{kuhn2009advances} for full deployment details). These data have previously been analysed using both discrete- and continuous-time movement models \citep[e.g.,][]{johnson2013estimating,mcclintock2014discrete,mcclintock2018momentuhmm}. Because Fastloc GPS fixes are acquired only when the animal surfaces, positions are recorded irregularly in time, calling for the continuous-time CRW of Section~\ref{subsec:ct_models}. The data consist of 241 fixes spanning a foraging trip 7--17 October 2007. The shortest interval between consecutive positions was 14.8 minutes and the longest 6.7 hours, with a median interval length of 29.7 minutes.
 
The positional data alone do not carry sufficient information about the state process here to reliably distinguish three states.
We therefore draw on two further sources of information: the hourly number of foraging dives recorded by the tag and the fix times themselves.
All three data streams (location, dives, fix times) are treated as proxies of a single, shared behavioral process. In accordance with Section~\ref{subsec:ct_models}, the state process $\{s_t\}$ is a continuous-time Markov chain with $S = 3$ states, which we interpreted as ``surface travel'', ``foraging'' and ``transit''.

Movement follows the integrated Ornstein--Uhlenbeck process of Section~\ref{subsec:ct_models}. 
The latent locations and velocities $\bm z_i = (\mu_i^x, \nu_i^x, \mu_i^y, \nu_i^y)$ are treated as random effects and observed with error through the GPS fixes, $\bm y_i = \bm\mu_i + \bm\varepsilon_i$, where we assume independent Student-$t$ distributions with scale $\sigma_{err}$ and $\omega$ degrees of freedom for the two components of $\bm\varepsilon_i$ and $\omega > 2$ so that the error variance exists. For small $\omega$, this model can thus absorb occasional large GPS outliers.
It is often assumed that Fastloc GPS locations have an isotropic error ellipse radius of 50\,m \citep[e.g.,][]{dujon2014accuracy}, but as this is only an approximation of the true accuracy, we estimate $\sigma_{err}$ and $\omega$ instead. 

\subsection{Acquisition times as a Markov-modulated Poisson process}
\label{subsec:mmpp}

Continuous-time movement models are typically formulated conditional on the observation times, treating them as uninformative with respect to the latent process of interest. This is appropriate when the sampling irregularity is exogenous, but in many marine systems the acquisition times may themselves be informative. A Fastloc GPS fix requires the tag to break the surface, and surfacing frequency depends on the behavioral state. For example, one might expect less surfacing during foraging. 
The acquisition times should therefore be treated as random variables whose event rate is driven by the same behavioral process. The natural model for this is the Markov-modulated Poisson process \citep[MMPP;][]{mews2025build}, which to our knowledge has not previously been integrated into a state-switching movement model, but could be very useful for marine animals whose surfacing frequency is state-dependent or terrestrial animals that utilize habitats with less reliable satellite coverage for certain behaviors (e.g., underground dens, dense forest, or deep canyons).

Within state $j$, acquisitions follow a Poisson process with rate $\lambda_j$. Collecting the rates in $\bm\Lambda = \operatorname{diag}(\lambda_1, \dots, \lambda_S)$ and writing $\Delta_i = t_i - t_{i-1}$ for the interval between consecutive acquisitions, the MMPP likelihood of the acquisition times $t_1, \dots, t_m$ alone is
\begin{equation*}
   \mathcal L_{\text{acq}}(\bm \theta)
= \bm\delta^{(1)} \bm \Lambda \left( \prod_{i=2}^{m} \exp\bigl( (\bm Q - \bm\Lambda)\Delta_i \bigr) \bm\Lambda \right)
 \bm 1^\top 
\end{equation*}
\citep{fischer1993markov}. The $(i,j)$ element of the propagator $\exp\bigl( (\bm Q - \bm\Lambda)\Delta \bigr)$ is the probability of moving from state $i$ to state $j$ over an interval of length $\Delta$ \emph{and} of no acquisition occurring within it, while $\bm\Lambda$ contributes the rate at which the observed event occurs. The propagator factorizes as
\begin{equation*}
    \exp\bigl( (\bm Q - \bm\Lambda)(t+s) \bigr) = \exp\bigl( (\bm Q - \bm\Lambda)t \bigr)\exp\bigl( (\bm Q - \bm\Lambda)s \bigr),
\end{equation*}
so an interval between two acquisitions may be split at intermediate time points without changing the likelihood. This allows us to evaluate the likelihood on a finer grid than the acquisition times, at which the movement process and the dive counts of the next section can also enter.

\subsection{Dive counts and the joint likelihood}
\label{subsec:dive_counts}

The second auxiliary stream is the hourly number of foraging dives, modeled as a second state-dependent Poisson process with rates $\kappa_1, \dots, \kappa_S$, with $\kappa_1 = 0$ fixed (i.e., no foraging dives during ``surface travel''; Appendix~\ref{app:case_study_fitting_details}). 
While the acquisition times are known exactly and enter through the MMPP propagator above, dive times are not recorded individually with only hourly totals being available. 
Treating them as another MMPP, conditional on the state being constant over an interval of length $\Delta$ (a further approximation), the number of dives in an interval of length $\Delta$ is then distributed as $\operatorname{Pois}(\kappa_j \Delta)$.

We evaluate the likelihood on a grid formed by the union of the acquisition times and a regular hourly lattice covering the period over which both locations and dive counts are available. The grid consists of $n = 469$ time points, of which 241 carry a GPS fix. Each point carries a latent location and velocity, which are integrated out. 
Since the acquisition times split some of the hourly dive bins into sub-intervals, the total number of dives within such an hour needs to be allocated to its sub-intervals. We do this by a multinomial draw with probabilities proportional to the sub-interval lengths (see Section~\ref{subsec:nfs_fitting}).

The forward algorithm then runs on this grid. The state is propagated over $(t_{i-1}, t_i]$ by $\bm\Gamma^{(i)} = \exp\bigl( (\bm Q - \bm\Lambda)\Delta_i \bigr)$, and at each grid point a diagonal matrix collects the state-dependent contributions attached to it. We attach to $t_i$ everything governed by the state prevailing over the interval that follows: the movement density over $(t_i, t_{i+1}]$, the dives apportioned to that interval, and the acquisition, if any, at $t_i$ itself. Writing $c_i$ for the dive count and $a_i \in \{0,1\}$ for the acquisition indicator this matrix is
\begin{equation*}
    \bm P_i = \operatorname{diag} \bigl( f_j(\bm z_{i+1} \mid \bm z_i) \cdot 
    f_{\text{Pois}}(c_i;\, \kappa_j \Delta_{i+1}) \cdot \lambda_j^{a_i} \bigr)_{j=1,\dots,S},
    \qquad i = 1, \dots, n-1 
\end{equation*}
with $\bm P_n = \bm I_S$ and where $f_j$ is the integrated-OU transition density in state $j$ (Appendix~\ref{app:ou_transition}). 
Collecting the three streams and the observation model, the resulting joint likelihood is
\begin{equation*}
\mathcal L(\bm\theta)
= \int f(\bm y \mid \bm z) \;
\Bigl( \bm\delta^{(1)} \bm P_1 \bigl( \prod_{i=2}^{n} \bm\Gamma^{(i)}\, \bm P_i \bigr) \bm 1^\top \Bigr) \; d \bm z ,
\end{equation*}
which is of the same form as Equation~\eqref{eqn:marginal_L}, augmented with the additional data streams.

\subsection{Model fitting}

\label{subsec:nfs_fitting}

We maximize the resulting approximate marginal likelihood in \texttt{RTMB}, evaluating the forward algorithm at bandwidth $k=10$ and treating the $4n$ latent locations and velocities as random effects, integrated out via the Laplace approximation. 
Initial values for $\bm z$ are the predictions of a single-state continuous-time correlated random walk fitted with \texttt{crawl} \citep{johnson2008continuous}. 

Since a single multinomial allocation of the hourly dive counts is arbitrary, we
repeat the model fit over 50 independent allocations of the dive counts and pool the results.
For uncertainty quantification we draw parameters and latent variables from their approximate joint posterior distribution from every fit and combine them, so the reported
uncertainty covers both the within-fit posterior and the variation between
allocations. The draws are obtained from the joint precision matrix of $\bm z$
and $\bm\theta$ returned by \texttt{RTMB} \citep{bates1988nonlinear, kristensen2015tmb}, and the fixed parameters are pooled by Rubin's rules (\citealp{rubin1987multiple}; Appendix~\ref{app:model_comparison}). 
State decoding uses the exact (non-banded) forward--backward and Viterbi recursions \citep{viterbi1967, zucchini2016hidden} evaluated at the estimated parameters and predicted $\hat{\bm z}_{\hat{\bm \theta}}$ and averaged over allocations. 
Fitting a single allocation took about 24 seconds, and 47 of the 50 allocations converged (Appendix~\ref{app:case_study_fitting_details}). 

\subsection{Results}

The two point processes carry most of the information regarding state separation. ``Foraging'' is defined by the highest dive rate of $\hat\kappa_2 = 7.10$ per hour, against $\hat\kappa_3 = 2.06$ in ``transit'' and (the fixed) zero in the ``surface travel'' state.
The acquisition rate also separates the states: a fix arrives on average every 49 minutes in the first state, every 66 minutes in transit and only every 110 minutes while foraging, so the position stream is thinned in proportion to the time the animal spends submerged. 

The movement process contributes to state separation only through the velocity reversion rate $\beta_j$. In the final model, we estimate a single diffusion coefficient $\hat\sigma = 1.079$\,km\,h$^{-3/2}$ (95\% CI 0.962--1.210), since a preliminary fit with state-specific diffusion coefficients yielded nearly identical estimates of 1.108, 1.111 and 1.092, with differences between states roughly four times smaller than their standard errors.
The velocity memories $1/\hat\beta_j$ are 13.3, 9.5 and 36.0\,h, the longest in transit, but their confidence intervals overlap. 

\begin{figure}
    \centering
    \includegraphics[width=1\linewidth]{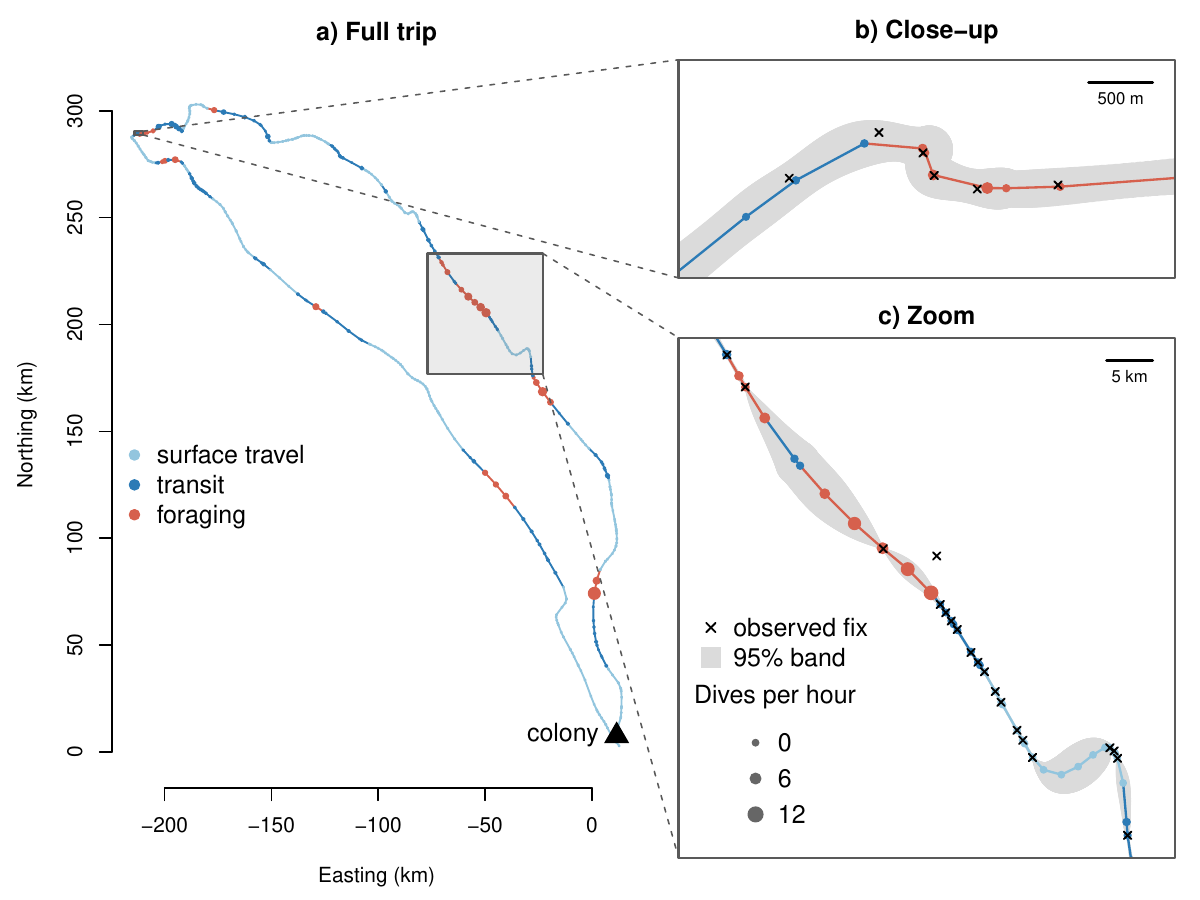}
    \caption{Smoothed latent track of the northern fur seal on the refined temporal grid, coloured by the pooled Viterbi-decoded state sequence, with point size proportional to the average number of dives. (a) Full foraging trip starting and ending at the colony (triangle); shaded boxes mark the sections shown in (b) and (c). (b) Close-up of a few kilometres, in which the offsets of individual observed positions (crosses) from the smoothed track are visible. (c) Zoom on a foraging bout; the band widens between the sparse fixes during foraging, and one displaced fix is discounted by the Student-$t$ error model. In (b) and (c), the grey band is the pointwise 95\% region of the latent locations, computed from path samples from the approximate joint posterior distribution.}
    \label{fig:mmmpp_decoded_track}
\end{figure}

The animal spent 59.2\% of the trip in surface travel, 9.5\% foraging and 31.3\%
in transit, against a stationary distribution of $(0.580, 0.115, 0.305)$ implied by
$\bm Q$, which is consistent with the 65\% of time devoted to non-diving behaviors across 11 northern fur seal foraging trips reported by \citet{joy2015linking}. Expected dwell times are 7.53, 1.46 and 1.99\,h, so foraging occurs in short
bouts embedded in longer periods of travel. 
The estimated generator indicates that the snapshot property is only mildly violated on the refined temporal grid. The fastest state has a mean dwell time of $1/\max_i \hat q_i = 1.46$\,h, so the one-hour cap on grid spacing keeps $\Delta_i$ below it (the condition of Section~\ref{subsec:ct_models}).
The state decoding proved insensitive to the dive allocation, with a mean per-point agreement of the Viterbi paths across allocations of 0.954. 
As should be expected, the pointwise 95\% region of the latent locations is narrow at the times of acquired fixes and wider at the grid points between them, with median widths of 0.37 and 0.79\,km, respectively, increasing to several kilometres during the longest gaps between fixes (Figure~\ref{fig:mmmpp_decoded_track}).

The estimated Student-$t$ scale was $\hat\sigma_{err} = 89.0$\,m (95\% CI 72.9--108.8\,m) with $\hat\omega = 2.89$ (2.41--3.90) degrees of freedom. The fitted model therefore places 95\% of the per-coordinate error within $\hat\sigma_{err}\, t_{0.975,\hat\omega} = 290$\,m. By comparison, the error commonly assumed for FastLoc GPS, an isotropic error ellipse with 50\,m radius, corresponds to Gaussian errors with $\sigma_{err} = 50/\sqrt{2} = 35.4$\,m per coordinate (\citealp{mcclintock2015modelling}; e.g., \citealp{dujon2014accuracy}), and hence to a 95\% per-coordinate bound of only 69\,m. This assumption would thus have been overly optimistic for these data.

\section{Discussion}

We have shown that state-switching correlated random walk models that account for location measurement error can be fitted efficiently in both discrete and continuous time, by combining the banded forward algorithm of \citet{fischer2026fast} with the Laplace approximation implemented in \texttt{TMB} and \texttt{RTMB}. 
By neglecting dependence beyond a finite lag, the banded approximation restores a sparse Hessian lost under the standard forward algorithm, so that the cost of the Laplace approximation is almost linear in the number of observations. This not only provides a practical route to fitting state-switching correlated random walks with measurement error to datasets that would otherwise be computationally prohibitive, but also to fitting other state-switching state-space models that incorporate more complex movement behaviors such as biased random walks and habitat selection \citep[e.g.,][]{hooten2017animal}.

Our simulation results showed that the banded approximation introduces negligible error at moderate bandwidths, even for highly persistent state processes. In addition to demonstrating that complex models can be rapidly and reliably fitted using our banded likelihood approach, the simulations also provided insights into properties of the state-switching CRW state-space model that have received little attention to date. 
As expected, accounting for measurement error substantially improved inference when observation error was non-negligible. 
There are, however, limits to what can be recovered from noisy and sparsely sampled tracks. 
Clearly, the degree of measurement error relative to the sampling rate and the movement characteristics of each state is important. When the measurement error is too large and/or the sampling rate is too coarse, the model is unable to identify correlation in the movement process. 
This is not an artifact of our approximations: under the same settings, the exact Bayesian treatment of the state-switching CRW state-space model in Appendix~C of \citet{michelot2019state} shows the same masking of the slower movement state owing to large measurement error. 
When movement is small relative to observation error, the data simply contain little information about the underlying movement process. Furthermore, if the sampling rate is too coarse relative to the degree of serial correlation in the state process, violations of the snapshot property can degrade both parameter estimation and state decoding. 
Coarser sampling introduces a trade-off as it increases displacement relative to measurement error but makes violations of the snapshot property more severe, which we mitigated in the case study by representing the latent process on a finer temporal grid than the observations. Measurement error, sampling frequency, and movement dynamics jointly determine how much information is available for inference. Making these models computationally tractable via the banded likelihood allows such interactions to be investigated, and our simulations provide, to our knowledge, the first investigation of their joint effect in state-switching CRWs.

In our case study, we showed that the state-switching continuous-time CRW state-space model can be embedded in a joint formulation in which additional data streams are driven by the same latent state process. This was necessary here since the location data alone could not separate the state process into three distinct modes. 
In particular, since a GPS fix requires the animal to surface, acquisition times form a behaviorally driven point process that informs the state process and is naturally modeled as a Markov-modulated Poisson process.
To our knowledge, this is the first example of a MMPP for the acquisition times being combined with a state-switching movement model. It applies whenever sampling depends on behavior, 
and the framework extends to other state-dependent observation processes.

Several computational and methodological extensions remain. Although the computations scale almost linearly with the number of observations, the computational graph built by (\texttt{R})\texttt{TMB} can require substantial memory for long tracks, so reducing its memory footprint is a natural next step. A second direction concerns the Laplace approximation itself, which is exact only when the integrand is Gaussian in $\bm z$. When the latent process is weakly informed by the data, it can distort the estimates, and the reported uncertainty additionally relies on approximate joint normality of $(\bm z, \bm\theta)$. 
Sparse MCMC approaches such as \citet{monnahan2026leveraging}, which use a sparse Hessian from an initial frequentist fit to precondition the sampler, avoid both approximations while retaining the sparse structure, offering a middle ground between our implementation and the exact but computationally demanding Bayesian treatment in Appendix~C of \citet{michelot2019state}. Despite room for further refinements, our banded likelihood approach to fitting state-switching movement models to error-prone, irregularly sampled telemetry data should help bridge the gap between a principled joint model and a computationally feasible one.

\section*{Acknowledgments}
\vspace{-0.3cm}
The findings and conclusions in the manuscript are those of the authors and do not necessarily represent the views of the National Marine Fisheries Service, NOAA. Any use of trade, product, or firm names does not imply an endorsement by the US Government.

\end{spacing}

\bibliographystyle{ecology}
\bibliography{references}

@article{jonsen2005robust,
  title={Robust state-space modeling of animal movement data},
  author={Jonsen, Ian D and Flemming, Joanna Mills and Myers, Ransom A},
  journal={Ecology},
  volume={86},
  number={11},
  pages={2874--2880},
  year={2005},
  publisher={Wiley Online Library}
}

@book{zucchini2016hidden,
  title={Hidden {M}arkov {M}odels for {T}ime {S}eries: {A}n {I}ntroduction using {R}},
  author={Zucchini, Walter and MacDonald, Iain L and Langrock, Roland},
  year={2016},
  publisher={Chapman and Hall/ CRC press},
  edition={2nd}
}

@article{auger2021guide,
  title={A guide to state-space modeling of ecological time series},
  author={Auger-M{\'e}th{\'e}, Marie and Newman, Ken and Cole, Diana and Empacher, Fanny and Gryba, Rowenna and King, Aaron A and Leos-Barajas, Vianey and Mills Flemming, Joanna and Nielsen, Anders and Petris, Giovanni and others},
  journal={Ecological {M}onographs},
  volume={91},
  number={4},
  pages={e01470},
  year={2021},
  publisher={Wiley Online Library}
}

@article{mcclintock2012general,
  title={A general discrete-time modeling framework for animal movement using multistate random walks},
  author={McClintock, Brett T and King, Ruth and Thomas, Len and Matthiopoulos, Jason and McConnell, Bernie J and Morales, Juan M},
  journal={Ecological {M}onographs},
  volume={82},
  number={3},
  pages={335--349},
  year={2012},
  publisher={Wiley Online Library}
}

@Manual{kristensen2025rtmb,
    title = {{RTMB}: `R' Bindings for {TMB}'},
    author = {Kasper Kristensen},
    year = {2026},
    note = {R package version 2.0},
    url = {https://CRAN.R-project.org/package=RTMB},
}

@article{kristensen2015tmb,
  author={Kristensen, Kasper and Nielsen, Anders and Berg, Casper W. and Skaug, Hans and Bell, Bradley M.},
  title={{TMB: automatic differentiation and {L}aplace approximation}},
  journal={Journal of {S}tatistical {S}oftware},
  year={2016},
  volume={70},
  number={i05}
}

@article{mcclintock2017incorporating,
  title={Incorporating telemetry error into hidden Markov models of animal movement using multiple imputation},
  author={McClintock, Brett T},
  journal={Journal of {A}gricultural, {B}iological and {E}nvironmental {S}tatistics},
  volume={22},
  number={3},
  pages={249--269},
  year={2017},
  publisher={Springer}
}

@Manual{koslikLaMa2026,
  title = {{L}a{M}a: {F}ast {N}umerical {M}aximum {L}ikelihood {E}stimation for {L}atent {M}arkov {M}odels},
  author = {Jan-Ole Fischer},
  year = {2026},
  note = {{R} package version 3.1.0},
  url = {https://CRAN.R-project.org/package=LaMa},
}

@article{mews2025build,
  title={How to build your latent {M}arkov model: {T}he role of time and space},
  author={Mews, Sina and Koslik, Jan-Ole and Langrock, Roland},
  journal={Statistical {M}odelling},
  volume={25},
  number={6},
  pages={481--507},
  publisher={SAGE Publications Sage India: New Delhi, India},
  year={2025}
}

@article{michelot2019state,
  title={State-switching continuous-time correlated random walks},
  author={Michelot, Th{\'e}o and Blackwell, Paul G},
  journal={Methods in {E}cology and {E}volution},
  volume={10},
  number={5},
  pages={637--649},
  year={2019},
  publisher={Wiley Online Library}
}

@article{johnson2008continuous,
  title={Continuous-time correlated random walk model for animal telemetry data},
  author={Johnson, Devin S and London, Joshua M and Lea, Mary-Anne and Durban, John W},
  journal={{E}cology},
  volume={89},
  number={5},
  pages={1208--1215},
  year={2008},
  publisher={Wiley Online Library}
}

@article{uhlenbeck1930theory,
  title={On the theory of the {B}rownian motion},
  author={Uhlenbeck, George E and Ornstein, Leonard S},
  journal={Physical {R}eview},
  volume={36},
  number={5},
  pages={823},
  year={1930},
  publisher={APS}
}

@article{morales2004extracting,
  title={Extracting more out of relocation data: building movement models as mixtures of random walks},
  author={Morales, Juan Manuel and Haydon, Daniel T and Frair, Jacqui and Holsinger, Kent E and Fryxell, John M},
  journal={{E}cology},
  volume={85},
  number={9},
  pages={2436--2445},
  year={2004},
  publisher={Wiley Online Library}
}

@article{blackwell1997random,
  title={Random diffusion models for animal movement},
  author={Blackwell, Paul G},
  journal={Ecological {M}odelling},
  volume={100},
  number={1-3},
  pages={87--102},
  year={1997},
  publisher={Elsevier}
}

@article{glennie2023hidden,
  title={Hidden Markov models: {P}itfalls and opportunities in ecology},
  author={Glennie, Richard and Adam, Timo and Leos-Barajas, Vianey and Michelot, Th{\'e}o and Photopoulou, Theoni and McClintock, Brett T},
  journal={Methods in {E}cology and {E}volution},
  volume={14},
  number={1},
  pages={43--56},
  year={2023},
  publisher={Wiley Online Library}
}

@article{fischer2026fast,
  title={Fast and scalable inference in hidden {M}arkov models with {G}aussian fields},
  author={Fischer, Jan-Ole},
  journal={Journal of {C}omputational and {G}raphical {S}tatistics},
  year={2026},
  note={in press}
}

@article{grainger2025finch,
  title={{FInCH}: fast statistical inference for continuous-time animal movement},
  author={Grainger, Dominic and Blackwell, Paul G},
  journal={{M}ethods in {E}cology and {E}volution},
  volume={16},
  number={7},
  pages={1437--1459},
  year={2025},
  publisher={Wiley Online Library}
}

@article{blackwell2016exact,
  title={Exact {B}ayesian inference for animal movement in continuous time},
  author={Blackwell, Paul G and Niu, Mu and Lambert, Mark S and LaPoint, Scott D},
  journal={Methods in {E}cology and {E}volution},
  volume={7},
  number={2},
  pages={184--195},
  year={2016},
  publisher={Wiley Online Library}
}

@article{fischer1993markov,
  title={The {M}arkov-modulated Poisson process {(MMPP)} cookbook},
  author={Fischer, Wolfgang and Meier-Hellstern, Kathleen},
  journal={Performance {E}valuation},
  volume={18},
  number={2},
  pages={149--171},
  year={1993},
  publisher={Elsevier}
}

@article{kuhn2009advances,
  title={Advances in the tracking of marine species: using GPS locations to evaluate satellite track data and a continuous-time movement model},
  author={Kuhn, Carey E and Johnson, Devin S and Ream, Rolf R and Gelatt, Thomas S},
  journal={Marine Ecology Progress Series},
  volume={393},
  pages={97--109},
  year={2009}
}

@article{johnson2013estimating,
  title={Estimating animal resource selection from telemetry data using point process models},
  author={Johnson, Devin S and Hooten, Mevin B and Kuhn, Carey E},
  journal={Journal of Animal Ecology},
  volume={82},
  number={6},
  pages={1155--1164},
  year={2013},
  publisher={Wiley Online Library}
}

@article{mcclintock2014discrete,
  title={When to be discrete: the importance of time formulation in understanding animal movement},
  author={McClintock, Brett T and Johnson, Devin S and Hooten, Mevin B and Ver Hoef, Jay M and Morales, Juan M},
  journal={Movement ecology},
  volume={2},
  number={1},
  pages={21},
  year={2014},
  publisher={BioMed Central London}
}

@article{mcclintock2018momentuhmm,
  title={momentuHMM: R package for generalized hidden Markov models of animal movement},
  author={McClintock, Brett T and Michelot, Th{\'e}o},
  journal={Methods in Ecology and Evolution},
  volume={9},
  number={6},
  pages={1518--1530},
  year={2018},
  publisher={Wiley Online Library}
}

@article{CODLING2005573,
title = {Sampling rate effects on measurements of correlated and biased random walks},
journal = {Journal of Theoretical Biology},
volume = {233},
number = {4},
pages = {573-588},
year = {2005},
issn = {0022-5193},
doi = {https://doi.org/10.1016/j.jtbi.2004.11.008},
url = {https://www.sciencedirect.com/science/article/pii/S0022519304005211},
author = {E.A. Codling and N.A. Hill}
}

@article{dupont2026inferring,
  title={Inferring resource selection and utilization distributions from irregular and error-prone animal tracking data},
  author={Dupont, Fanny and McClintock, Brett T and Fischer, Jan-Ole and Marcoux, Marianne and Hussey, Nigel E and Auger-M{\'e}th{\'e}, Marie},
  journal={arXiv preprint arXiv:2606.12566},
  year={2026}
}

@book{bates1988nonlinear,
  title={Nonlinear {R}egression {A}nalysis and its {A}pplications},
  author={Bates, Douglas M and Watts, Donald G},
  volume={2},
  year={1988},
  publisher={Wiley New York}
}

@article{viterbi1967,
  title={Error bounds for convolutional codes and an asymptotically optimum decoding algorithm},
  author={Viterbi, Andrew},
  journal={{IEEE} {T}ransactions on {I}nformation {T}heory},
  volume={13},
  number={2},
  pages={260--269},
  year={1967},
  publisher={IEEE}
}

@article{kays2015terrestrial,
  title={Terrestrial animal tracking as an eye on life and planet},
  author={Kays, Roland and Crofoot, Margaret C and Jetz, Walter and Wikelski, Martin},
  journal={Science},
  volume={348},
  number={6240},
  pages={aaa2478},
  year={2015},
  publisher={American Association for the Advancement of Science}
}

@book{hooten2017animal,
  title={Animal {M}ovement: {S}tatistical {M}odels for {T}elemetry {D}ata},
  author={Hooten, Mevin B and Johnson, Devin S and McClintock, Brett T and Morales, Juan M},
  year={2017},
  publisher={CRC press}
}

@article{patterson2008state,
  title={State--space models of individual animal movement},
  author={Patterson, Toby A and Thomas, Len and Wilcox, Chris and Ovaskainen, Otso and Matthiopoulos, Jason},
  journal={Trends in {E}cology \& {E}volution},
  volume={23},
  number={2},
  pages={87--94},
  year={2008},
  publisher={Elsevier}
}

@article{jonsen2020continuous,
  title={A continuous-time state-space model for rapid quality control of argos locations from animal-borne tags},
  author={Jonsen, Ian D and Patterson, Toby A and Costa, Daniel P and Doherty, Philip D and Godley, Brendan J and Grecian, W James and Guinet, Christophe and Hoenner, Xavier and Kienle, Sarah S and Robinson, Patrick W and others},
  journal={Movement {E}cology},
  volume={8},
  number={1},
  pages={31},
  year={2020},
  publisher={Springer}
}

@article{jonsen2019movement,
  title={Movement responses to environment: fast inference of variation among southern elephant seals with a mixed effects model},
  author={Jonsen, ID and McMahon, CR and Patterson, TA and Auger-M{\'e}th{\'e}, Marie and Harcourt, Robert and Hindell, MA and Bestley, Sophie},
  year={2019},
  journal={Ecology},
  volume={100},
  number={1},
  publisher={Wiley Online Library}
}

@article{albertsen2015fast,
  title={Fast fitting of non-Gaussian state-space models to animal movement data via {T}emplate {M}odel {B}uilder},
  author={Albertsen, Christoffer Moesgaard and Whoriskey, Kim and Yurkowski, David and Nielsen, Anders and Flemming, Joanna Mills},
  year={2015},
  journal={Ecology},
  volume={96},
  number={10},
  publisher={Wiley Online Library}
}

@article{monnahan2026leveraging,
  title={Leveraging Sparsity to Improve No-U-Turn Sampling Efficiency for Hierarchical Bayesian Models},
  author={Monnahan, Cole C and Kristensen, Kasper and Thorson, James T and Carpenter, Bob},
  journal={arXiv preprint arXiv:2603.02437},
  year={2026}
}

@book{rubin1987multiple,
  author    = {Rubin, Donald B.},
  title     = {Multiple {I}mputation for {N}onresponse in {S}urveys},
  publisher = {John Wiley \& Sons},
  address   = {New York},
  year      = {1987}
}

@article{barnard1999small,
  author  = {Barnard, John and Rubin, Donald B.},
  title   = {Small-sample degrees of freedom with multiple imputation},
  journal = {Biometrika},
  volume  = {86}, 
  number = {4}, 
  pages = {948--955}, 
  year = {1999}
}

@book{norris1997markov,
  author    = {Norris, J. R.},
  title     = {Markov {C}hains},
  publisher = {Cambridge University Press},
  year      = {1997},
  series    = {Cambridge Series in Statistical and Probabilistic Mathematics},
  address   = {Cambridge}
}

@article{langrock2012flexible,
  title={Flexible and practical modeling of animal telemetry data: hidden Markov models and extensions},
  author={Langrock, Roland and King, Ruth and Matthiopoulos, Jason and Thomas, Len and Fortin, Daniel and Morales, Juan M},
  journal={Ecology},
  volume={93},
  number={11},
  pages={2336--2342},
  year={2012},
  publisher={Wiley Online Library}
}

@article{calabrese2016ctmm,
  title={ctmm: an R package for analyzing animal relocation data as a continuous-time stochastic process},
  author={Calabrese, Justin M and Fleming, Chris H and Gurarie, Eliezer},
  journal={Methods in Ecology and Evolution},
  volume={7},
  number={9},
  pages={1124--1132},
  year={2016},
  publisher={Wiley Online Library}
}

@article{mcclintock2015modelling,
  title={Modelling animal movement using the Argos satellite telemetry location error ellipse},
  author={McClintock, Brett T and London, Joshua M and Cameron, Michael F and Boveng, Peter L},
  journal={Methods in Ecology and Evolution},
  volume={6},
  number={3},
  pages={266--277},
  year={2015},
  publisher={Wiley Online Library}
}

@article{joy2015linking,
  title={Linking northern fur seal dive behavior to environmental variables in the eastern Bering Sea},
  author={Joy, Ruth and Dowd, Michael G and Battaile, Brian C and Lestenkof, Pamela M and Sterling, Jeremy T and Trites, Andrew W and Routledge, Richard D},
  journal={Ecosphere},
  volume={6},
  number={5},
  pages={1--22},
  year={2015},
  publisher={Wiley Online Library}
}

@article{dujon2014accuracy,
  title={The accuracy of Fastloc-GPS locations and implications for animal tracking},
  author={Dujon, Antoine M and Lindstrom, R Todd and Hays, Graeme C},
  journal={Methods in Ecology and Evolution},
  volume={5},
  number={11},
  pages={1162--1169},
  year={2014},
  publisher={Wiley Online Library}
}

@article{scharf2017imputation,
  title={Imputation approaches for animal movement modeling},
  author={Scharf, Henry and Hooten, Mevin B and Johnson, Devin S},
  journal={Journal of {A}gricultural, {B}iological and {E}nvironmental {S}tatistics},
  volume={22},
  number={3},
  pages={335--352},
  year={2017},
  publisher={Springer}
}

\newpage

\appendix

\section{Transition densities of the integrated Ornstein--Uhlenbeck process}
\label{app:ou_transition}

We state the transition densities of the continuous-time movement model of Section~\ref{subsec:ct_models}, following \citet{johnson2008continuous} and \citet{michelot2019state}. Since the formulation is isotropic, the $x$ and $y$ components evolve independently, so it suffices to consider a single dimension $d \in \{x, y\}$ with $\bm z^d_t = (\mu^d_t, \nu^d_t)^\top$. For a time step of length $\Delta > 0$, solving \eqref{eqn:ctcrw_sde} gives
\begin{equation*}
\nu^d_{t+\Delta} = e^{-\beta \Delta}\, \nu^d_t + \zeta^d,
\qquad
\mu^d_{t+\Delta} = \mu^d_t + \frac{1 - e^{-\beta \Delta}}{\beta}\, \nu^d_t + \xi^d,
\end{equation*}
where $(\xi^d, \zeta^d)$ is a zero-mean bivariate normal vector, independent of $\bm z^d_t$. Hence
\begin{equation*}
\bm z^d_{t+\Delta} \mid \bm z^d_t \;\sim\; \mathcal N_2\bigl( \bm A(\Delta)\, \bm z^d_t,\; \bm V(\Delta) \bigr),
\qquad
\bm A(\Delta) = \begin{pmatrix} 1 & \dfrac{1 - e^{-\beta \Delta}}{\beta} \\[2mm] 0 & e^{-\beta \Delta} \end{pmatrix},
\end{equation*}
with $\bm V(\Delta) = \begin{pmatrix} v^{\mu\mu} & v^{\mu\nu} \\ v^{\mu\nu} & v^{\nu\nu} \end{pmatrix}$ and
\begin{align*}
v^{\mu\mu}(\Delta) &= \frac{\sigma^2}{\beta^2} \left( \Delta - \frac{2\bigl(1 - e^{-\beta \Delta}\bigr)}{\beta} + \frac{1 - e^{-2\beta \Delta}}{2\beta} \right), \\
v^{\mu\nu}(\Delta) &= \frac{\sigma^2}{2\beta^2} \bigl( 1 - e^{-\beta \Delta} \bigr)^2, \\
v^{\nu\nu}(\Delta) &= \frac{\sigma^2}{2\beta} \bigl( 1 - e^{-2\beta \Delta} \bigr).
\end{align*}
With $\bm z_i = (\mu_i^x, \nu_i^x, \mu_i^y, \nu_i^y)^\top$ as in Section~\ref{sec:inference}, the transition density over $(t_i, t_{i+1}]$ is the product over both dimensions,
\begin{equation*}
f(\bm z_{i+1} \mid \bm z_i) = \prod_{d \in \{x, y\}} f_{\mathcal N_2} \bigl( \bm z^d_{i+1};\; \bm A(\Delta_{i+1})\, \bm z^d_i,\; \bm V(\Delta_{i+1}) \bigr),
\end{equation*}
i.e.\ a four-dimensional Gaussian with block-diagonal mean matrix and covariance.

Two consequences are used in Section~\ref{sec:ct_sims}.
First, as $\Delta \to \infty$, $v^{\nu\nu} \to \sigma^2 / (2\beta)$, the stationary variance of each velocity component. Second, if $\nu^d_t$ is drawn from this stationary distribution, the displacement $\mu^d_{t+\Delta} - \mu^d_t$ has variance
\begin{equation*}
\left( \frac{1 - e^{-\beta \Delta}}{\beta} \right)^2 \frac{\sigma^2}{2\beta} + v^{\mu\mu}(\Delta)
= \frac{\sigma^2}{\beta^2} \left( \Delta - \frac{1 - e^{-\beta \Delta}}{\beta} \right),
\end{equation*}
which is the quantity $\text{SD}(\Delta_\mu)^2$ used there.

For small $\beta \Delta$, the expressions above involve cancellation between terms of similar size.
Their limits are $v^{\mu\mu} \to \sigma^2 \Delta^3 / 3$, $v^{\mu\nu} \to \sigma^2 \Delta^2 / 2$ and $v^{\nu\nu} \to \sigma^2 \Delta$, i.e.\ integrated Brownian motion. Evaluating $1 - e^{-x}$ via \texttt{expm1} avoids loss of precision in this regime.
Furthermore, in our implementation, a small constant ($10^{-10}$) is added to $v^{\mu\mu}$ and $v^{\nu\nu}$ to keep $\bm V(\Delta)$ numerically positive definite for very short intervals.

\section{Simulation experiments}
\label{app:sims}

\subsection{Discrete time}
\label{sec:dt_sims}

We conducted a simulation experiment using the discrete-time state-switching CRW of Section~\ref{subsec:dt_models} with $S = 2$ states, $\bm\Sigma_{\eta, s} = \sigma_s^2 \bm I_2$ and $\bm\Sigma_\varepsilon = \sigma_{err}^2 \bm I_2$, in order to assess the validity of the Laplace approximation for this non-linear, non-Gaussian likelihood and to compare the state-space model with a baseline model that ignores measurement error. As in Section~\ref{subsec:accuracy_cost}, the persistence and speed parameters were $\bm\gamma = (0.1, 0.9)$ and $\bm\sigma = (3, 7)$, corresponding to slower, more tortuous movement in state~1 and faster, more directed movement in state~2, and $\sigma_{err}$ was fixed at its true value. This is common in practice, where $\sigma_{err}$ is often treated as approximately known from the tag.
The continuous-time simulations of Section~\ref{sec:ct_sims} estimate $\sigma_{err}$, which is arguably the harder problem.

State transition probabilities were modeled using a logit link,
\begin{equation*}
    \text{logit} [ \Pr(s_t = j \mid s_{t-1} = i) ] = \alpha^{(i,j)}_0 + z_t \alpha^{(i,j)}_1,
\end{equation*}
with $\alpha^{(1,2)}_0 = \alpha^{(2,1)}_0 = -2$, $\alpha^{(1,2)}_1 = -0.5$ and $\alpha^{(2,1)}_1 = 0.5$. We defined the spatial covariate as $z_t = z(\bm\mu_t) = 5 \sin(2 \pi \mu_{t,1} / 10) \cdot \cos(2 \pi \mu_{t,2} / 10)$, though in practice such covariates would be extracted from raster data \citep[e.g., satellite imagery, elevation maps, land cover maps;][]{dupont2026inferring}. Crucially, the covariate is evaluated at the \emph{true} location, which is \emph{unknown} at the model-fitting stage, so a model that ignores measurement error evaluates it at the wrong position.

We examined four levels of measurement error, $\sigma_{err} \in \{0.15, 0.30, 0.60, 0.90\}$, corresponding to 5, 10, 20 and 30 percent of the smaller state-dependent standard deviation $\sigma_1$. For each level, we simulated 100 tracks of length $5{,}000$ and fitted two models with \texttt{RTMB}: a baseline CRW that treats the observed locations as error-free, and the state-space model in which the true locations $\bm\mu$ are latent variables integrated out via the Laplace approximation. The banded likelihood was evaluated at $k = 25$, a conservative choice given that estimates were numerically indistinguishable from those at $k = 30$ already at $k = 20$ under a far more persistent state process (Section~\ref{subsec:accuracy_cost}).

\begin{figure}
    \centering
    \includegraphics[width=0.9\textwidth]{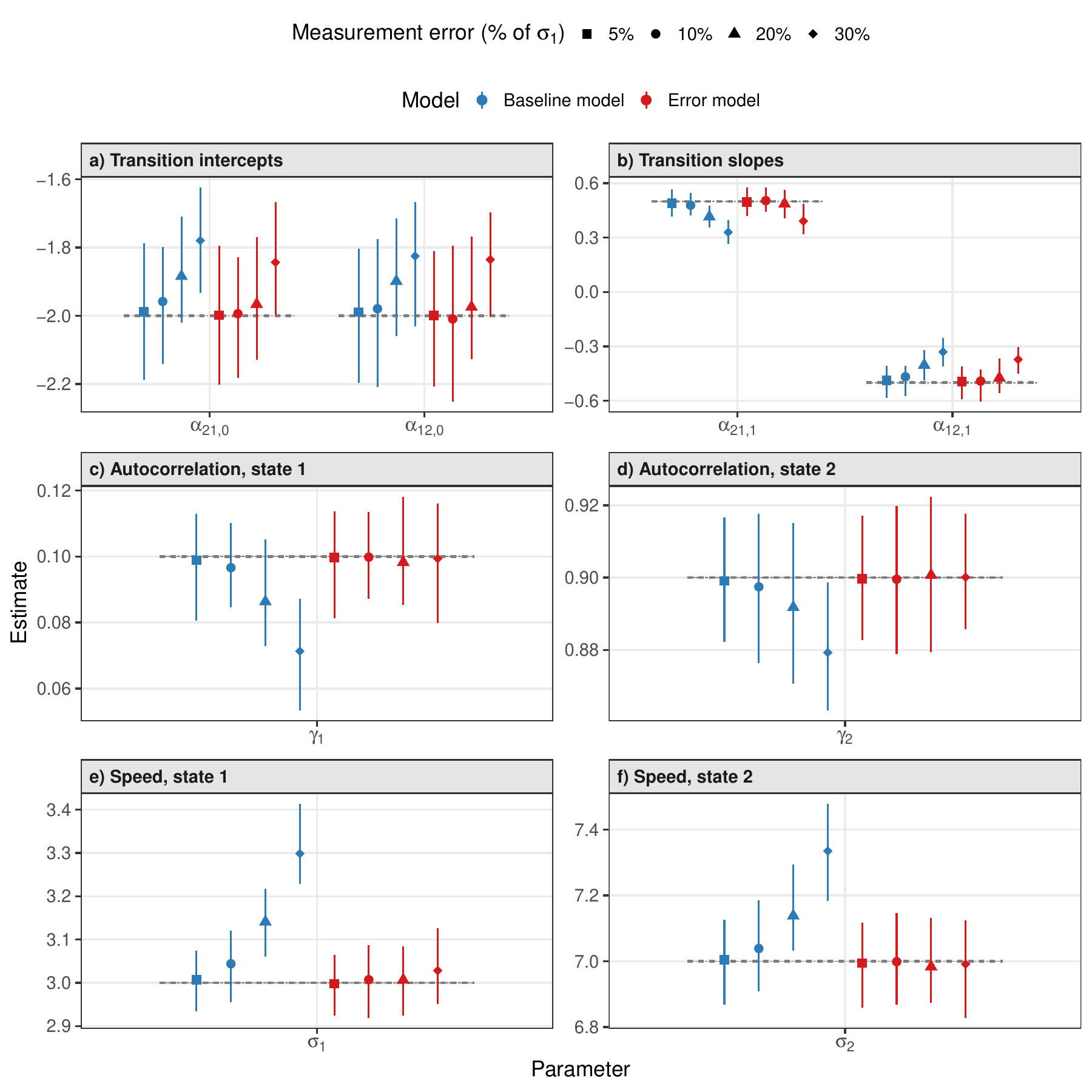}
    \caption{Median and 95\% quantile intervals for the discrete-time CRW experiment with
    $\bm{\gamma} = (0.1,0.9)$ and $\boldsymbol{\sigma}= (3,7)$, by degree of
    measurement error $(\sigma_{err})$, for the model accounting for measurement error and
    for the baseline model that does not. Dashed black lines indicate true parameter values.}
    \label{fig:SSCRW_simPlot1}
\end{figure}

The model accounting for measurement error outperforms the baseline model for almost all parameters and error levels (Figure~\ref{fig:SSCRW_simPlot1}). For the state-dependent autocorrelation and speed parameters $\gamma_s$ and $\sigma_s$, the baseline model performs well at low error levels (5 and 10~percent of $\sigma_1$), but its bias grows with the error level: autocorrelation is underestimated and speed is overestimated. 
At 20~percent, this bias is clearly visible for $\gamma_1$, $\sigma_1$ and $\sigma_2$, and less pronounced for $\gamma_2$. At 30~percent, none of the 95~percent quantile intervals contains the true value (for $\gamma_2$ only marginally).
In contrast, the model accounting for measurement error recovers the state-dependent parameters with negligible bias at all error levels, at the cost of slightly wider intervals as the error increases. The only visible deviation is a slight upward bias in $\sigma_1$ at 30~percent. This is expected, as the movement variability in state~1 is closest in magnitude to the measurement error, making the two hardest to separate.

For the transition parameters, both models again perform well at low error levels. For the baseline model, the slopes are clearly attenuated towards zero from 20~percent onwards, with quantile intervals no longer containing the true values, and the intercepts are biased upwards, most visibly at 30~percent. This attenuation is the consequence of evaluating the covariate at the (wrong) observed rather than the true locations.
The model accounting for measurement error shows only very small bias in both intercepts and slopes at 20~percent. This is notable given that the covariate is never observed but is evaluated at the latent locations, which are integrated out. 
At 30~percent, however, this model also deteriorates: the slopes are attenuated towards zero, although less so than in the baseline model, and their intervals no longer contain the true values, while the bias in the intercepts is comparable to that of the baseline model. 

Decoding accuracy is barely affected by ignoring measurement error. It decreases from 91.9~percent at 5~percent error to 90.2~percent (baseline) and 90.4~percent (error model) at 30~percent. 
Despite the substantial parameter bias, the baseline model thus decodes states almost as well.
This is to be expected because the two states are well separated, so the most likely state sequence is rather insensitive to moderately biased state-dependent parameters.

\subsection{Continuous time}
\label{sec:ct_sims}

We also performed simulation experiments using the state-switching continuous-time correlated random walk (CTCRW) of \citet{michelot2019state} described in Section \ref{subsec:ct_models}. Two simulations were performed based on the velocity reversion rate $(\beta_s)$ and diffusion coefficient $(\sigma_s)$ of the movement process for states $s \in \{1,2\}$: 1) $\boldsymbol{\beta}=\{1.20,0.11\}$ and $\boldsymbol{\sigma}=\{2, 7 \}$, corresponding to slower, more tortuous movement in state 1 and much faster, more directed movement in state 2; and 2) $\boldsymbol{\beta}=\{1,0.3\}$ and $\boldsymbol{\sigma}=\{1, 3 \}$, where the movement properties are similar but less distinct as in the simulation performed by \citet{michelot2019state} in their Appendix C. State transition rates were modeled using a log link:
$
\log(q_{ij}) = \alpha^{(i,j)}_0+z \alpha^{(i,j)}_1,
$
where $\alpha^{(i,j)}_0=\log(0.03)$ for $i \ne j$ (as in \citealp{michelot2019state}), $\alpha^{(1,2)}_1=0.5$, $\alpha^{(2,1)}_1=-0.5$, and the spatial covariate $z_t=z(\boldsymbol{\mu}_t)=5 \sin(2 \pi \mu_{t,1} / 10) \cdot \cos(2 \pi \mu_{t,2} / 10)$ (as in Section \ref{sec:dt_sims}).

We simulated the joint continuous-time process using the transition density of the CTCRW for the movement process \citep{michelot2019state} and the exact approach of \citet{blackwell2016exact} for the state process. We simulated forward in target increments of  
$\bar{\Delta}=0.01$ for the first set of simulations and $\bar{\Delta}=0.1$ for the second set (for consistency with \citealp{michelot2019state}). We examined four scenarios for the degree of bivariate normal measurement error $\sigma_{err} \in \{10^{-6},0.1,0.5,2\}$ and two scenarios for a thinning factor of the observations $r \in \{10,100\}$, where $n=N/r$ observations were randomly sampled without replacement to produce the datasets used for model fitting. We set $N=10{,}000$ when $r=10$ and $N=100{,}000$ when $r=100$, thereby yielding $n=1{,}000$ observations per simulation with $\mathbb{E}(\Delta_t)=\bar{\Delta}_t r$.

For each set of simulation experiments, 100 datasets were generated and fitted to the banded likelihood CTCRW using a bandwidth parameter of $k=10$ using \texttt{TMB} with both the true locations $(\boldsymbol{\mu})$ and velocities $(\bm{\nu})$ treated as random effects. This is a complex model with $1{,}000 \times 2 \times 2 = 4{,}000$ random effects, so we tried a range of initial values for the optimization to guard against convergence to local minima. These included the true fixed parameter values, empirically-derived initial values, and randomly drawn initial values. The true locations $(\boldsymbol{\mu})$ were always initialized at the observed locations $(\mathbf{y})$ and the true velocities $(\bm{\nu})$ were initialized at zero. Performance was evaluated based on the model's ability to recover the true generating parameter values and state decoding accuracy based on the Viterbi and forward-backward (i.e., state probability) algorithms \citep[e.g.,][]{zucchini2016hidden}.

We note that there are several key differences between this implementation of the CTCRW with location measurement error and that of \citet{michelot2019state} in their Appendix C. First, we estimate the measurement error term $(\sigma_{err})$ instead of assuming it is known. Second, we include a latent spatial covariate $(z_t)$ in the state transition rates. 
Lastly, \citet{michelot2019state} used Bayesian analysis methods to integrate over the exact time of state switches, whereas we assume, for the movement transition density, that the state remains constant between observations.
This means violations of the snapshot property are inevitable and should become more problematic as the thinning factor $(r)$ increases relative to the degree of serial correlation in the state process. However, this assumption coupled with the banded likelihood is what allows us to rapidly fit the model using maximum likelihood methods and investigate numerous simulation scenarios. Such an investigation of the properties of the CTCRW under measurement error would be very computationally demanding and prohibitively time consuming using exact Bayesian methods. For example, the single replicate performed by \citet{michelot2019state} required $600{,}000$ MCMC iterations (requiring approximately 30 minutes on an Apple M2 Max with 64GB RAM) to achieve effective sample sizes $>400$ for the movement process parameters from a single chain, whereas the banded likelihood CTCRW can be fitted to $1{,}000$ observations in about 1 minute using \texttt{TMB}.

\begin{figure}
    \centering
    \includegraphics[width=0.85\textwidth]{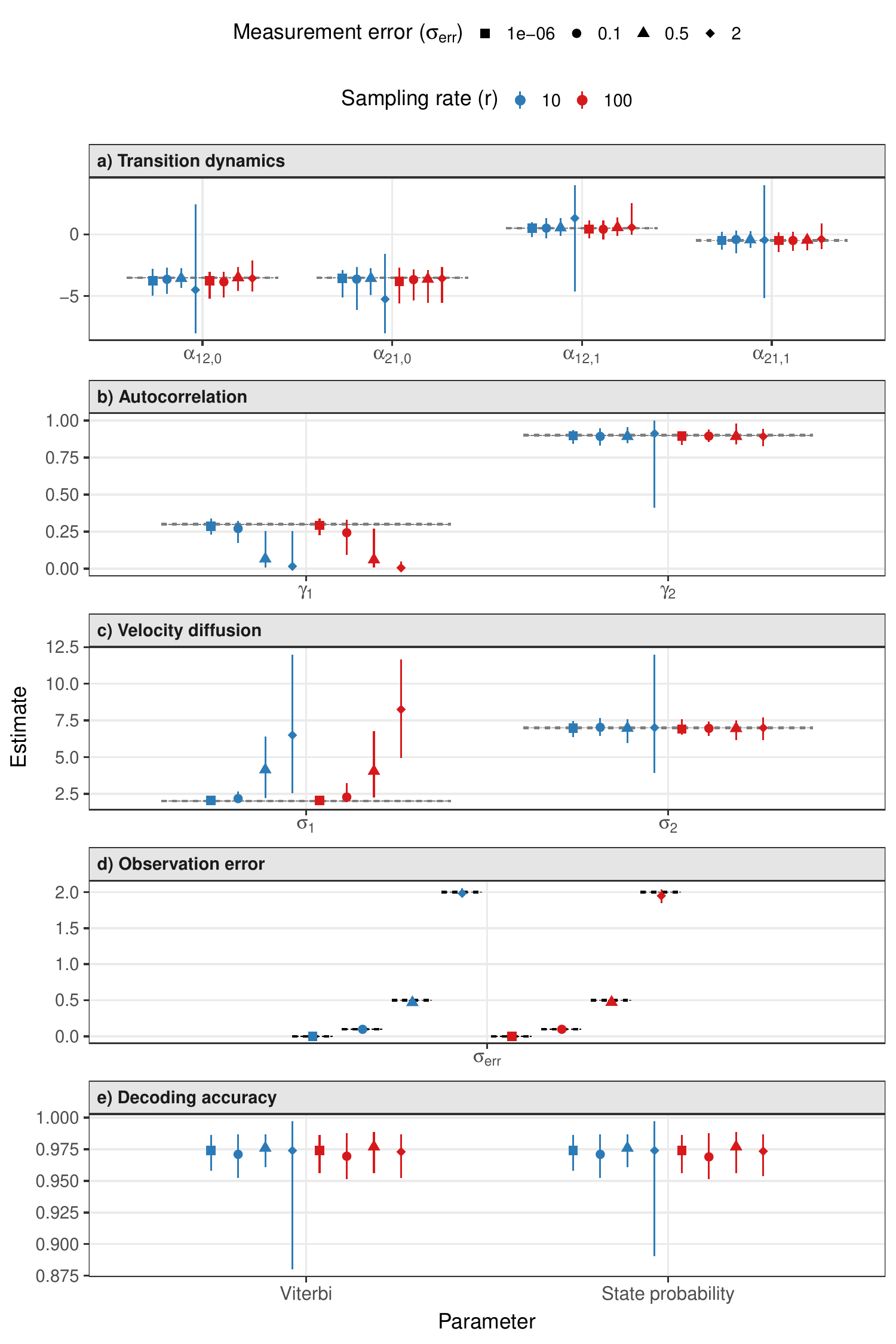}
    \caption{Median and 95\% quantile intervals for the first set of CTCRW simulations with $\boldsymbol{\beta}=\{1.20,0.11\}$ and $\boldsymbol{\sigma}=\{2, 7 \}$. Data were generated with a baseline temporal resolution of $\bar{\Delta}=0.01$. Dashed black lines indicate true parameter values. Note that $\gamma_s = \exp(-\beta_s) \in (0,1)$. Error bars for the scenario with $\sigma_{err}=2$ and $r=10$ that intersect the y-axis limits represent 95\% quantile intervals that have been truncated for visual clarity.}
    \label{fig:MS-CTCRW_simPlot1}
\end{figure}

In the first set of simulation experiments (Figure~\ref{fig:MS-CTCRW_simPlot1}), characterized by more distinct behavioral states ($\boldsymbol{\beta}=\{1.20,0.11\}$, $\boldsymbol{\sigma}=\{2, 7\}$) and a fine baseline temporal resolution ($\bar{\Delta}=0.01$), the model successfully recovered the true parameters and achieved high decoding accuracy when observation error was negligible or low ($\sigma_{err} \in \{10^{-6}, 0.1\}$). However, performance began to degrade at higher error levels ($\sigma_{err} \in \{0.5, 2\}$), particularly for state 1 at the lower thinning factor ($r=10$) with $N=10,000$. This degradation is driven by a low signal-to-noise ratio; because the time between observations is small ($\mathbb{E}(\Delta_t) = 0.1$), the true spatial displacement of the track becomes masked by the large observation error radius. Consequently, the model struggles to isolate the underlying movement signal from the noise, leading it to overestimate the diffusion coefficient of the slower state, underestimate its velocity autocorrelation $\gamma_1 = \exp(-\beta_1)$, and exhibit increased uncertainty in the transition dynamics. When the thinning factor is increased to $r=100$ with $N=100,000$, the expected displacement between observations increases ($\mathbb{E}(\Delta_t) = 1.0$), which improves the signal-to-noise ratio and allows the model to more accurately estimate the parameters and decode the hidden states even under relatively large measurement error. A useful metric for evaluating the model's ability to identify the states for a given level of measurement error and sampling frequency is:
\begin{equation*}
R = \frac{\text{SD}(\Delta_{\mu})}{\sigma_{err}},
\end{equation*}
where
\begin{equation*}
\text{SD}(\Delta_{\mu})=\sqrt{\frac{\sigma^2_s}{\beta^2_s}\left(\Delta_t - \frac{1-\exp(-\beta_s \Delta_t)}{\beta_s}\right)}
\end{equation*}
\citep{johnson2008continuous}. If this ratio is $<1$, then the movement for state $s$ is smaller than the error radius, and its signal is obscured. For example, with $\sigma_{err}=2$ and $\Delta_t=0.1$, we have $R=0.065$ for state 1 and $R=0.76$ for state 2. With $\sigma_{err}=2$ and $\Delta_t=1$, we have $R=0.54$ for state 1 and $R=7.5$ for state 2. 

\begin{figure}
    \centering
    \includegraphics[width=0.85\textwidth]{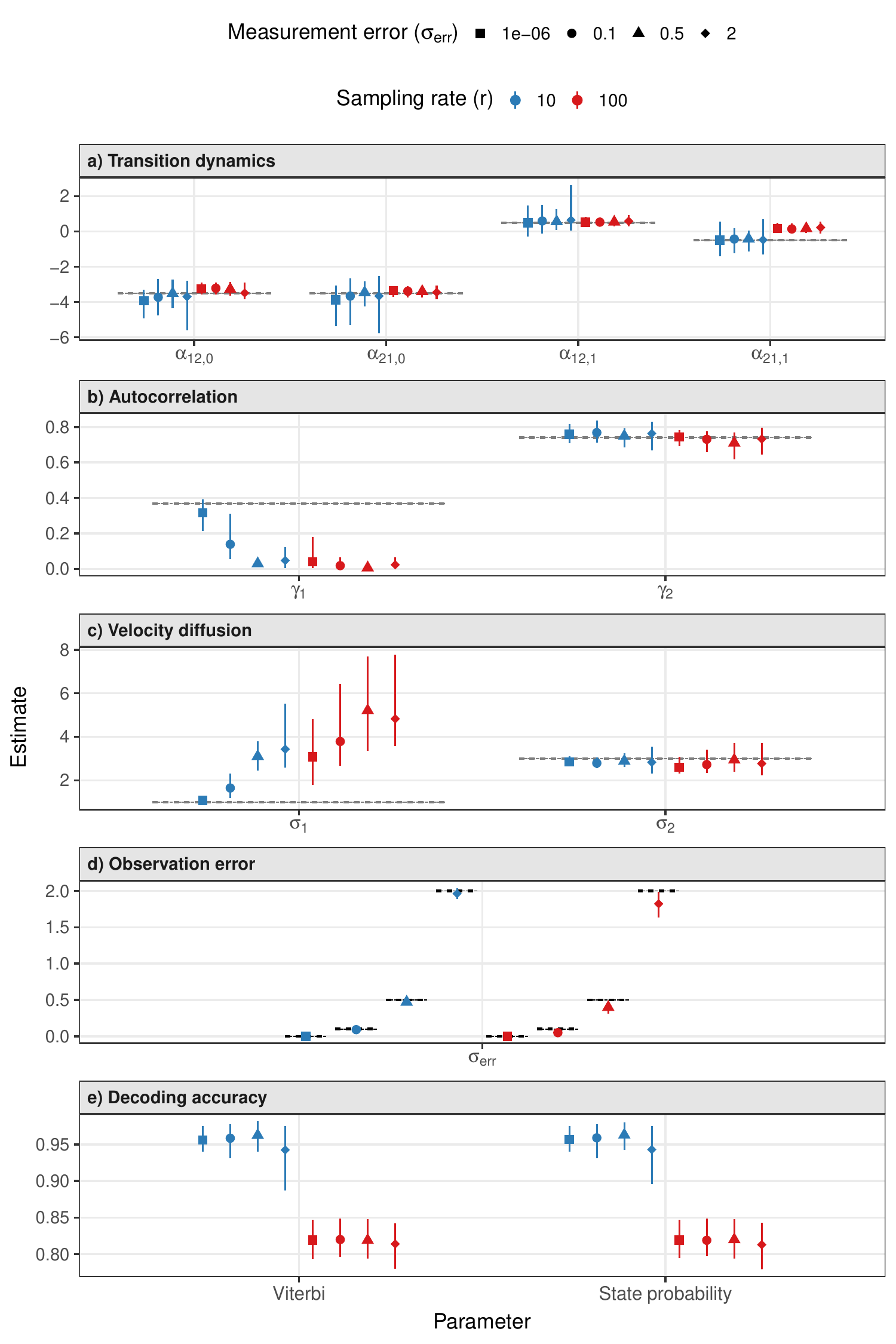}
    \caption{Median and 95\% quantile intervals for the second set of CTCRW simulations with $\boldsymbol{\beta}=\{1,0.3\}$ and $\boldsymbol{\sigma}=\{1, 3 \}$. Data were generated with a baseline temporal resolution of $\bar{\Delta}=0.1$ for consistency with \citet{michelot2019state}. Dashed black lines indicate true parameter values. 
    }
    \label{fig:MS-CTCRW_simPlot2}
\end{figure}

The second set of simulation experiments (Figure \ref{fig:MS-CTCRW_simPlot2}) featured less distinct behavioral states ($\boldsymbol{\beta}=\{1,0.3\}$, $\boldsymbol{\sigma}=\{1, 3\}$) and a coarser baseline temporal resolution ($\bar{\Delta}=0.1$) as in \citet{michelot2019state}. Because the baseline time step is ten times larger than in the first set of simulations, the expected spatial displacement between observations is substantially longer, yielding an inherently higher signal-to-noise ratio. However, two distinct factors degraded the estimation of the slower state's movement parameters ($\gamma_1, \sigma_1$). First, the masking effect of measurement error is evident in all scenarios except when $r=10$ and observation error is negligible ($\sigma_{err} = 10^{-6}$); the model consistently overestimates the diffusion coefficient and underestimates the velocity autocorrelation of the slower state in the presence of any meaningful measurement error. For example, with $\sigma_{err}=2$ and $\Delta_t=1$, we have $R=0.31$ for state 1 and $R=1.85$ for state 2. With $\sigma_{err}=2$ and $\Delta_t=10$, we have $R=1.5$ for state 1 and $R=13.1$ for state 2. Second, despite higher signal-to-noise ratios for both states, the decreased sampling frequency ($r=100$) introduces noticeable bias into the slower state's parameters even when measurement error is negligible ($\sigma_{err} = 10^{-6}$). This is likely driven by a degradation of the detectable correlation in the track \citep[e.g.,][]{CODLING2005573} coupled with violations of the snapshot property because the time interval between observations is so large ($\mathbb{E}(\Delta_t) = 10$). Consequently, while the faster state is well-captured, the blurring of the slower state by these two factors ultimately leads to a noticeable decrease in overall state decoding accuracy and an inability to recover the (latent) spatial covariate effect $\alpha^{(2,1)}_1$. Unlike in the first set of simulations, we also note that non-negligible measurement error (i.e., $\sigma_{err} \in \{0.1,0.5,2\}$) tended to be underestimated when $r=100$. This again suggests measurement error coupled with decreased sampling frequencies can make it difficult for the model to distinguish the latent state process from noise. 

Our results are consistent with the scenario investigated by \citet{michelot2019state} with $\boldsymbol{\beta}=\{1,0.3\}$ $(\boldsymbol{\gamma}=\{0.37,0.74\})$, $\boldsymbol{\sigma}=\{1, 3\}$, $\bar{\Delta}=0.1$, $r=10$, and $\sigma_{err}=2$ using Bayesian analysis methods. Based on $400,000$ iterations (after $200,000$ iteration burn-in) of their MCMC algorithm, the posterior means were $\sigma_1=1.82$ (95\% CI: 0.76, 4.40), $\gamma_1=\exp(-\beta_1) = 0.17$ (95\% CI: 0.00, 0.41), $\sigma_2=3.05$ (95\% CI: 2.68, 3.49), and $\gamma_2 = 0.72$ (95\% CI: 0.66, 0.78), with 96\% state decoding accuracy. This indicates that such large measurement error masks the movement process for state~1, and is not necessarily attributable to violations of the snapshot property, the banded likelihood approximation, the Laplace approximation, the inclusion of a latent spatial covariate in the state transition rates, or the absence of prior distributions using our maximum likelihood approach.

These CTCRW simulation experiments not only demonstrate that this complex model can be rapidly and reliably fitted using our banded likelihood approach, they also provide insights into properties of the model that have received little attention to date. Clearly, the degree of measurement error relative to the sampling rate and the movement characteristics of each state is important. When the measurement error is too large and/or the sampling rate is too coarse, the model is unable to identify correlation in the movement process. Furthermore, if the sampling rate is too coarse relative to the degree of serial correlation in the state process, violations of the snapshot property can degrade both parameter estimation and state decoding.

\section{Case study details}
\label{app:model_comparison}

\subsection{Fitting details}
\label{app:case_study_fitting_details}

A total of four approximations are involved:
(i) the transition densities of the integrated OU process assume the state to be constant between grid points --- the violation of the snapshot property described in
Section~\ref{subsec:ct_models}, limited here by the one-hour cap on grid spacing
and solely affecting $\bm P_i$, since $\bm\Gamma^{(i)}$ still permits switching
within an interval;
(ii) the hourly dive totals are apportioned to sub-intervals as described in Sections \ref{subsec:dive_counts} and \ref{subsec:nfs_fitting};
(iii) the latent locations and velocities are integrated out by the Laplace
approximation, which is exact only for a Gaussian integrand and hence
approximate under the Student-$t$ observation density and point-process likelihood;
(iv) the forward recursion is evaluated in banded form at $k = 10$.

We fixed $\kappa_1 = 0$, since it was driven to the boundary in every fit when left free, and the resulting flat direction degraded the conditioning of the joint Hessian. The initial distribution was fixed at the uniform $\bm\delta^{(1)} = (1/S, \dots, 1/S)$, which is inconsequential for a track of this length.

Initial values for the latent locations and velocities are the predictions of a single-state continuous-time correlated random walk fitted with \texttt{crawl} \citep{johnson2008continuous}. The fixed parameters are started at $q_{ij} = e^{-2} \approx 0.14$, $\bm\beta = (0.08, 0.10, 0.03)$, $\sigma = 1$, $\bm\kappa = (0, 6, 1.5)$, $\bm\lambda = (1.5, 0.5, 1)$, $\sigma_{err} = 1$\,km and $\omega = 7$, the movement values being chosen so that the implied stationary mean speeds bracket the plausible range for the three states.

Fitting a single model to the $n = 469$ grid points took approximately 24 seconds (range 16.9--39.4\,s) on one core of an Apple M2 chip with 16~GB of memory, so the full set of 50 allocations requires about 20 minutes. Of the 50 allocations, 47 converged with maximum gradient components below $1.8\times 10^{-3}$; the remainder are excluded from the pooled summaries. The joint Hessian is well conditioned for all but a small minority of the retained fits, the exceptions being those in which a transition rate has itself run to the boundary (Section~\ref{app:model_comparison}).


\subsection{Model restrictions}

In addition to $\kappa_1 = 0$, the final model reported in Section~\ref{subsec:nfs_fitting} imposes two restrictions: a single diffusion coefficient $\sigma$ shared by the three states, and $q_{1\to2} = 0$. This section sets out the evidence for both. We write

\begin{center}
\begin{tabular}{lll}
\toprule
 & restriction & free fixed parameters \\
\midrule
$M_0$ & $\kappa_1 = 0$ & 19 \\
$M_1$ & $M_0$ and $\sigma_1 = \sigma_2 = \sigma_3$ & 17 \\
$M_2$ & $M_1$ and $q_{1\to2} = 0$ & 16 \\
\bottomrule
\end{tabular}
\end{center}

\noindent
so that $M_2 \subset M_1 \subset M_0$. All three are fitted to the same dive
allocations with the same random-effect structure and bandwidth, so their Laplace-approximate marginal likelihoods are comparable.

\paragraph{A common diffusion coefficient}

Fitted freely in $M_0$, the three diffusion coefficients are statistically indistinguishable. 
Pooled across allocations the estimates are $1.108$, $1.111$ and $1.092$, a spread of $0.017$ on the log scale against an average standard error of $0.066$ for the three $\log\sigma_j$, so the differences between states are roughly four times smaller than the uncertainty in any one of them.
This is not an artefact of the well-known $\beta$--$\sigma$ trade-off within a state, since the largest within-state correlation between $\log\beta_j$ and $\log\sigma_j$ is only $0.32$, so the three are separately estimable and simply turn out to be equal.

Consistent with this, AIC falls from $2351.9$ to $2348.2$ when the restriction is imposed.
Imposing the restriction changes nothing substantive: the common estimate $\hat\sigma = 1.079$ (95\% CI $0.962$--$1.210$) lies inside every state-specific interval, and $M_2$ and $M_0$ agree on $0.987$ of the decoded states. The three states remain cleanly separated by the dive rate, the acquisition rate and $\beta_j$.

\paragraph{A structural zero in the generator}

The rate $q_{1\to2}$, from surface travel directly to foraging, is estimated at the boundary in all 47 retained allocations of $M_0$, with a mean $\log \hat q_{1\to2}$ of $-20.4$. This suggests that the animal does not switch directly between surface travel and foraging. Since the likelihood is flat in the direction of a parameter at the boundary, the Hessian of $M_0$ was positive definite in only 18 of the 47 fits, against 43 of 47 for $M_2$. The standard errors of the fixed effects are therefore not usable in $M_0$, while they are in $M_2$.

\subsection{Pooling across allocations}

The fixed parameters reported in Section~\ref{subsec:nfs_fitting} are pooled over allocations by Rubin's rules \citep{rubin1987multiple}: the estimate is the mean of the per-allocation estimates, and its total variance is $T = W + (1 + 1/m)B$, with $W$ the mean within-allocation variance and $B$ the variance between allocations. We also report $(1 + 1/m)B / T$, the share of the total uncertainty attributable to the allocation. It is largest for the two estimated dive rates, at $0.26$ and $0.37$, which the allocation perturbs directly, and falls below $0.03$ for the velocity parameters and the error model. 
Strictly, these rules were derived for proper imputations of missing data. Our allocations are draws of the unobserved within-hour dive times, but they are drawn under a constant within-hour rate rather than from their conditional distribution under the fitted model, so they are not proper imputations in this sense, and the pooled variances should be regarded as approximate. 
With $m = 47$ the normal approximation used for the intervals is adequate and no small-sample correction to the degrees of freedom
\citep{barnard1999small} is needed.

\end{document}